\documentclass{fairmeta}

\usepackage{amsmath,amssymb,amsfonts,amsthm}
\usepackage[T1]{fontenc}
\usepackage{lmodern}
\usepackage{adjustbox}
\usepackage{array}
\usepackage{enumitem}
\usepackage{url}
\usepackage{booktabs}
\usepackage{multirow}
\usepackage{algorithm}
\usepackage{algpseudocode}

\providecommand{\Description}[1]{}

\crefname{appendix}{Appendix}{Appendices}
\Crefname{appendix}{Appendix}{Appendices}

\title{AutoKernel: Crossing the Opaque Custom-Call Wall via HLO-Boundary-Aware Bi-Level Optimization on Cloud TPU v7x}

\author[1]{Rabimba Karanjai}

\affiliation[1]{PayPal AI}

\contribution{Correspondence: \href{mailto:rkaranjai@paypal.com}{\texttt{rkaranjai@paypal.com}}}
\date{December 2026}

\abstract{
Automated kernel synthesis optimizes tensor operators on isolated micro-benchmarks under the assumption that local speedups compose inside full models. Under whole-graph XLA compilation on Cloud TPUs, that assumption fails: registering a custom Pallas kernel inserts an opaque compiler barrier that severs matrix-unit epilogue fusions and introduces tensor tile-layout mismatches against surrounding compiled code. As a result, a Pallas RMSNorm kernel that runs $1.14\times$ faster in isolation slows down compiled prefill by up to $9\%$ on Cloud TPU v7x, while custom gated-MLP kernels either exhaust on-chip vector memory at compile time or substantially inflate HBM traffic.

We formulate whole-model TPU optimization as a bi-level problem and build AutoKernel, a system that places graph-boundary selection above kernel synthesis. Given hardware profiling traces, an outer selector identifies and prunes net-negative custom-call boundaries (preserving fused matrix-unit epilogues and avoiding un-amortized HBM retiling), and routes surviving bottlenecks to the lowest-overhead remedy: graph-level dispatch repair, algebraic scan rewrites, or inner on-chip Pallas synthesis. Across three pretrained language model families (Gemma-4, Qwen3, and a held-out Llama-3.2 model) on Cloud TPU v7x, AutoKernel accelerates compiled autoregressive decode by $1.21\times$ to $1.82\times$ in counterbalanced trials ($1.47\times$ standalone and $1.60\times$ co-activated zero-shot on Llama-3.2), reduces LoRA training peak memory by up to $3.0$\,GiB at step-time parity while outperforming OpenXLA Tokamax's cross-entropy kernel by $1.6\times$ to $8.9\times$, and preserves validation perplexity and fine-tuning convergence.
}

\begin{document}
\maketitle

\section{Introduction}
\label{sec:intro}

Automated kernel synthesis has become a primary lever for accelerating modern language models. From polyhedral and template schedule search~\cite{Chen2018automated,Zheng2020ansor,Tillet2019triton} to graph superoptimization~\cite{Wu2025mirage} and LLM-driven evolutionary code generation~\cite{Novikov2025alphaevolve,Liao2026kernelevolve,Cao2026search}, synthesis engines replace hand-tuned tensor operators with machine-discovered schedules. Benchmarks such as KernelBench~\cite{Ouyang2025kernelbench} evaluate these systems on isolated operator harnesses: swap one PyTorch operator, measure paired wall-clock latency on fixed shapes, and keep any kernel faster than the baseline. Under eager GPU execution, where adjacent operators already materialize intermediates in global memory unless fused manually~\cite{Dao2022flashattention,Dao2024flashattention2,Spector2025thunderkittens,Hsu2024liger}, isolated speedups typically compose into end-to-end gains.

Whole-graph XLA compilation on Google Cloud TPUs~\cite{Jouppi2017datacenter,Jouppi2023optically,CloudTpuSystemArch2026} breaks that contract. Under native PyTorch/TPU compilation (\texttt{torch.compile} over \texttt{torch\_tpu} and PJRT~\cite{Ansel2024pytorch,TorchTpuCustomKernels2026}), XLA fuses elementwise chains, reductions, and matrix-multiply epilogues across an entire transformer step, assigning High-Bandwidth Memory (HBM) versus on-chip Vector Memory (VMEM) residency and physical 2D tile layouts globally~\cite{OpenXlaTiledLayout2026}. Dropping a custom Pallas Mosaic kernel~\cite{Bradbury2018jax,JaxPallasDocs2026} into a compiled model interrupts those global passes because XLA lowers the kernel to an opaque custom-call barrier~\cite{OpenXlaXprofCustomCall2026}. XLA cannot fuse upstream Matrix Multiply Unit (MXU) epilogues into an opaque call, cannot inspect its arithmetic intensity, and must insert explicit copy and reshape operations whenever its output tile layout disagrees with downstream consumers.

\begin{figure*}[t]
  \centering
  \includegraphics[width=\textwidth]{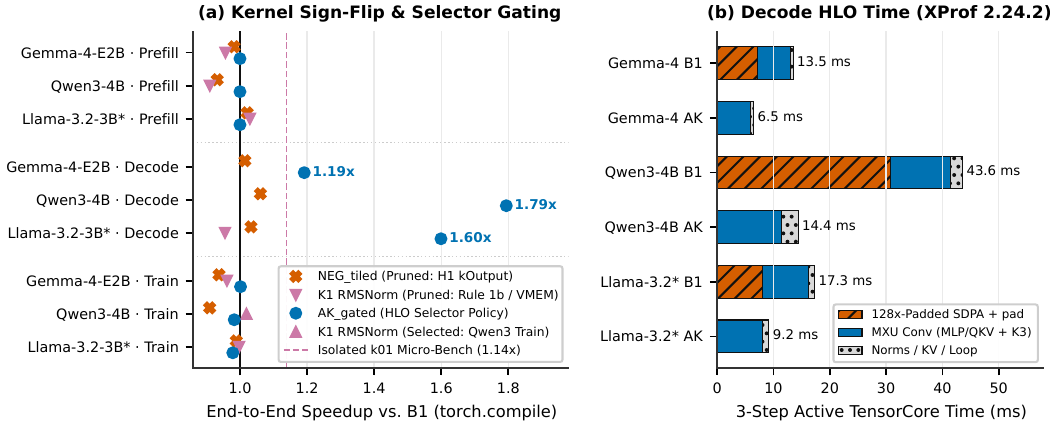}
  \caption{The HLO-boundary sign-reversal paradox on Cloud TPU v7x (isolated ablations). \textbf{(a)} A Pallas Mosaic TPU RMSNorm kernel (\texttt{k01}, deployed as \texttt{K1}) with a $1.139\times$ standalone paired speedup slows down compiled $S=512$ prefill across \texttt{Gemma-4-E2B} ($0.957\times$) and \texttt{Qwen3-4B} ($0.910\times$) and flips sign across architectures in $S=512$ LoRA training, whereas HLO-gated bi-level selection (\texttt{AK\_gated}) retains native XLA fusion on HBM-resident prefill and reaches $1.192\times$ to $1.794\times$ end-to-end speedups in compiled \texttt{StaticCache} decode (*held-out \texttt{Llama-3.2-3B-Instruct}). \textbf{(b)} Exact 3-step XProf 2.24.2 active TensorCore HLO breakdown on \texttt{StaticCache} decode: \texttt{AK\_gated} eliminates $100\%$ of $128\times$-padded FlashAttention and \texttt{pad}/\texttt{broadcast} overhead across \texttt{Gemma-4} ($13.5 \rightarrow 6.5$\,ms), \texttt{Qwen3-4B} ($43.6 \rightarrow 14.4$\,ms), and held-out \texttt{Llama-3.2*} ($17.3 \rightarrow 9.2$\,ms).}
  \Description{Two-panel chart showing how standalone Pallas RMSNorm speedups reverse sign in HBM-resident prefill and training while yielding 1.19x to 1.79x gains in StaticCache decode via 100\% elimination of 128x-padded FlashAttention.}
  \label{fig:paradox}
\end{figure*}

Figure~\ref{fig:paradox} shows how sharply this custom-call wall reverses local gains on Cloud TPU v7x (Ironwood)~\cite{CloudTpu7xDocs2026}. Using a hardware-guided low-level hill-climbing loop, we synthesized a single-pass VMEM-resident Pallas RMSNorm~\cite{Zhang2019root} kernel (\texttt{k01}, deployed as \texttt{K1}) that achieves a $1.14\times$ standalone paired speedup at $95\%$ vector-ALU utilization. Deployed blindly across full transformer graphs, however, \texttt{K1} slows compiled prefill by $4.3\%$ on Gemma-4-E2B~\cite{Team2026gemma,TpuRecipesGemma4Ironwood2026} and $9.0\%$ on Qwen3-4B~\cite{Yang2025qwen} in isolated ablations ($2.9\%$ and $9.3\%$ in $N=6$ counterbalanced trials), and flips sign across architectures in LoRA fine-tuning~\cite{Hu2022lora}, degrading Gemma-4-E2B while accelerating Qwen3-4B. XProf hardware traces expose the mechanism: for HBM-resident activations, XLA formats surrounding tensors in 8-sublane tiles while 2D Pallas custom calls emit 16-sublane tiles, inflating data-formatting time $5.4\times$ and HBM evictions $24.7\times$ across Gemma-4's 242 normalization boundaries. Replacing gated MLP activations (SwiGLU/GeGLU~\cite{Shazeer2020variants}) is worse still: severing XLA's MXU output-epilogue fusion triggers compile-time scoped-VMEM exhaustion when untiled and inflates downstream HBM traffic by $25\%$ to $76\%$ even when 2D-tiled inside VMEM.

Existing TPU kernel libraries and compiler knobs fail to clear this wall. Auditing OpenXLA Tokamax~\cite{OpenXlaTokamax2026} on TPU v7x turns up no Mosaic TPU kernels for RMSNorm, gated MLPs, or single-token grouped-query decode attention~\cite{Ainslie2023training}. Its sole overlapping Mosaic kernel, fused linear cross-entropy, suffers an $8.9\times$ to $12.7\times$ slowdown on non-power-of-two vocabularies such as Qwen3-4B, omits logit softcapping ($+9.3$\,nats loss error on Gemma-4-E2B), and miscomputes prompt-masked loss denominators. Raising XLA's scoped-VMEM compiler limit backfires for the opposite reason: reserving $60$\,MiB for custom-call scratch space starves XLA's unscoped VMEM allocator and increases training step latency by $7.9\%$ to $16.3\%$ (and over $20\%$ when combined with custom Pallas calls).

The lesson is straightforward: before synthesizing a faster kernel, the optimizer must decide whether crossing the custom-call boundary pays off at all. We formulate whole-model TPU optimization as a bi-level problem and implement it in AutoKernel (\texttt{autokernel}). At the outer level, AutoKernel extracts structural operator-family signatures from baseline XProf traces and enforces two compiler-boundary gates: pruning fused MXU output epilogues and pruning un-amortized HBM tile-layout boundaries. Surviving bottlenecks are routed to the lowest-overhead mechanism: (i)~graph and dispatch repair for cache guard breaks and $128\times$ query-padded decode FlashAttention (\texttt{K3}), (ii)~compile-clean algebraic scan chunking for large-vocabulary softcapped cross-entropy (\texttt{K2}) alongside per-layer embedding freeze (\texttt{K4}), and (iii)~inner hardware-guided Pallas VMEM synthesis with native 1D weight staging (\texttt{K1}) only where activations stay VMEM-resident or backward fragmentation amortizes retiling. Our evaluation is explicitly scoped to a single Cloud TPU v7x core and compiled Hugging Face static-cache decode rather than multi-chip collectives or paged continuous-batching servers, and held-out Llama-3.2-3B underwent isolated single-run ablations and XProf audits without $N=6$ repeated trials after our shared nodepool scaled down.

\paragraph{Summary of Contributions.}
This paper makes four contributions, which organize the remainder of the manuscript:
\begin{enumerate}
  \item \textbf{Mechanistic characterization of the custom-call wall (Sections~\ref{sec:background} and~\ref{sec:inner_k01}).} Using XProf HLO, memory, and low-level instruction telemetry on TPU v7x, we isolate the two compiler mechanisms that invert standalone Pallas speedups (MXU epilogue severance and HBM tile-layout retiling), and show that eliminating all vector-register spills is sub-optimal when spill avoidance doubles unpack instructions at $95\%$ vector occupancy.
  \item \textbf{Bi-level boundary-aware optimization (Sections~\ref{sec:method} and~\ref{sec:system}).} We formulate whole-model TPU optimization as a deterministic outer HLO selector paired with four composable interventions (\texttt{K1}--\texttt{K4}) and zero-graph-break static-cache and embedding-boundary guards under full-graph \texttt{torch.compile}.
  \item \textbf{Multi-family and zero-shot held-out validation (Sections~\ref{sec:methodology}--\ref{sec:eval_ablation}).} Across pretrained Gemma-4-E2B ($4.6$B), Qwen3-4B ($4.0$B), and held-out Llama-3.2-3B ($3.2$B) on WikiText-2~\cite{Merity2017pointer}, our outer selector chooses the best-performing or statistically tied policy across all $6/6$ calibrated model--regime pairs (capturing every unanimous speedup and pruning every standalone and unanimous regression) and transfers zero-shot to Llama-3.2-3B without threshold retuning ($1.47\times$ standalone; $1.60\times$ co-activated in decode).
  \item \textbf{Statistical, parity, and hardware attribution (Sections~\ref{sec:eval_b2_b3}, \ref{sec:eval_parity}, \ref{sec:eval_stats}, and~\ref{sec:eval_xprof}).} Across 42 isolated-subprocess ablations, 96 counterbalanced trials ($N=6$), OpenXLA Tokamax comparisons, 128-prompt perplexity audits, and 100-step LoRA runs~\cite{Loshchilov2019decoupled}, AutoKernel delivers $1.21\times$ and $1.82\times$ paired median decode speedups in $N=6$ trials ($p = 0.03125$), $1.47\times$ standalone and $1.60\times$ co-activated decode speedups in isolated ablations on held-out Llama-3.2-3B, and $1.0$ to $3.0$\,GiB LoRA memory savings with preserved numerical parity and convergence.
\end{enumerate}

\section{Background and the HLO-Boundary Paradox}
\label{sec:background}

Understanding why isolated kernel speedups invert inside compiled TPU models requires examining how Cloud TPU v7x hardware, XLA's whole-graph fusion passes, and PyTorch's custom-call boundary interact.

\subsection{Cloud TPU v7x Architecture and \texttt{torch\_tpu}}
\label{sec:tpu7x}

A single Google Cloud TPU v7x (Ironwood) TensorCore chip~\cite{CloudTpu7xDocs2026,CloudTpuSystemArch2026} pairs high matrix-compute density with a narrow on-chip vector memory hierarchy. Each core combines dual $128 \times 128$ systolic Matrix Multiply Units (MXUs) delivering $1{,}028.75$\,TFLOP/s of peak \texttt{bf16} throughput with a 128-lane, 8-sublane Vector Processing Unit (VPU/VALU), $65{,}472$\,KiB ($63.94$\,MiB) of merged scoped Vector Memory (VMEM, HLO memory space \texttt{S(1)}), SparseCore offload engines for gather/scatter embedding operations~\cite{Jouppi2023optically}, and $94.74$\,GiB of usable HBM at $3{,}433.23$\,GiB/s peak bandwidth. Under the Roofline model~\cite{Williams2009roofline}, these hardware ratios place the chip's \texttt{bf16} ridge point at $279.085$\,FLOP/byte ($1{,}028.75 \times 10^{12} / 3{,}686.4 \times 10^9$), substantially higher than earlier TPU v5e~\cite{CloudTpuV5eDocs2026} and v6e~\cite{CloudTpuV6eDocs2026} generations. Operators well below $279$\,FLOP/byte, including normalization, gated activations, and low-batch autoregressive decode, are therefore bounded by HBM traffic, VMEM residency, or host dispatch latency unless fused into adjacent matrix contractions.

Native PyTorch executes on Cloud TPUs through \texttt{torch\_\allowbreak tpu} (\texttt{torch.device\allowbreak("tpu")}), which replaces deprecated \texttt{torch\_\allowbreak xla} bindings with two compilation modes. \texttt{Defer\allowbreak And\allowbreak Fuse} (\texttt{B0}) queues lazy per-step operation clusters, whereas whole-graph \texttt{torch.compile\allowbreak(backend=\allowbreak"tpu")} (\texttt{B1}) traces full forward and backward graphs through TorchDynamo and AOTAutograd~\cite{Ansel2024pytorch} into stable HLO modules compiled by XLA and dispatched via PJRT. Custom kernels are authored in JAX Pallas~\cite{Bradbury2018jax,JaxPallasDocs2026} for the Mosaic TPU lowering target (\texttt{pltpu}) and exposed to PyTorch autograd and TorchDynamo through \texttt{torch.\allowbreak tpu.\allowbreak pallas.\allowbreak jax\_op}~\cite{TorchTpuCustomKernels2026}.

\subsection{How \texttt{tpu\_custom\_call} Breaks Whole-Graph XLA}
\label{sec:custom_call_wall}

When XLA compiles an unmodified PyTorch transformer (\texttt{B1}), its fusion passes organize compute into two primary HLO categories that determine memory traffic and layout:
\begin{itemize}
  \item \textbf{\texttt{kOutput} (output/convolution) fusions:} XLA fuses elementwise epilogues, such as gated MLP activations $\text{SiLU}(X W_{\text{gate}}) \odot (X W_{\text{up}})$ (SwiGLU) and $\text{GELU}_{\tanh}(X W_{\text{gate}}) \odot (X W_{\text{up}})$ (GeGLU)~\cite{Shazeer2020variants}, directly into the VREG/VMEM output stream of the preceding MXU \texttt{convolution}/\texttt{dot} instruction, writing only the contracted result to HBM.
  \item \textbf{\texttt{kLoop} (loop) fusions:} Reductions and point-wise chains that cannot attach to an MXU producer, such as RMSNorm $y = \frac{x}{\sqrt{\frac{1}{H}\sum_{j=1}^H x_j^2 + \epsilon}} \odot w$~\cite{Zhang2019root}, run as vector loop fusions reading and writing XLA-chosen layouts.
\end{itemize}

Registering a Pallas kernel via \texttt{jax\_op} disrupts this global optimization because XLA lowers the boundary to an opaque \texttt{tpu\_\allowbreak custom\_\allowbreak call} instruction~\cite{OpenXlaXprofCustomCall2026}. Unlike native HLO operations, an opaque custom call imposes three structural costs:
\begin{enumerate}
  \item \textbf{Epilogue severance:} Wrapping SwiGLU or GeGLU in a custom call prevents XLA from attaching the activation to the preceding MXU epilogue. Both full-width intermediate projections $[B \cdot S, D_{\text{inter}}]$ must materialize in HBM, and any custom call whose static VMEM footprint exceeds XLA's per-instruction scoped VMEM budget aborts compilation with \texttt{RESOURCE\_\allowbreak EXHAUSTED (\allowbreak e1001: Compile\allowbreak Time\allowbreak Scoped\allowbreak Vmem\allowbreak Oom)}.
  \item \textbf{Tile-layout mismatch (\texttt{T(8,128)} vs.\ \texttt{T(16,128)}):} On TPU v7x, XLA formats surrounding \texttt{bf16} 2D activations in \texttt{\{1,0:\allowbreak T(8,128)\allowbreak(2,1)\}}~\cite{OpenXlaTiledLayout2026} matching the VPU's 8-sublane $\times$ 128-lane geometry, and keeps $S=1$ decode activations in VMEM \texttt{\{1,0:\allowbreak T(8,128)\allowbreak(2,1)S(1)\}} (or small $M \le 8$ rows in \texttt{T(8,128)}). By contrast, HBM-resident 2D Pallas Mosaic calls ($M \ge 16$) emit 16-sublane outputs \texttt{\{1,0:\allowbreak T(16,128)\allowbreak(2,1)\}}. Whenever activations spill to HBM ($B \cdot S \ge 512$), XLA must insert \texttt{as\_strided} flattens, \texttt{copy} retiling ops, and asynchronous \texttt{copy-done} transfers at every custom-call boundary.
  \item \textbf{Cost-model opacity and VMEM contention:} XLA assigns zero FLOPs and zero bytes to opaque custom calls~\cite{OpenXlaXprofCustomCall2026}, blinding roofline accounting and overlap scheduling. Simultaneously, custom-call scratch buffers compete against XLA's unscoped VMEM allocator inside the shared $65{,}472$\,KiB on-chip pool.
\end{enumerate}

\subsection{Complementary Bottlenecks Left Unsolved by XLA}
\label{sec:xla_pathologies}

Avoiding custom calls entirely does not yield optimal performance either: stock \texttt{torch.compile} (\texttt{B1}) leaves three severe bottlenecks across modern open-weight transformers (\texttt{Gemma-4-\allowbreak E2B}~\cite{Team2026gemma}, \texttt{Qwen3-4B}~\cite{Yang2025qwen}, and \texttt{Llama-3.2-\allowbreak 3B}~\cite{Grattafiori2024llama}):
\begin{itemize}
  \item \textbf{$128\times$ Mosaic FlashAttention query padding ($S=1$ decode):} \texttt{torch\_tpu} lowers \texttt{F.scaled\_\allowbreak dot\_\allowbreak product\_\allowbreak attention} to XLA's \texttt{scaled\_\allowbreak dot\_\allowbreak product\_\allowbreak cudnn\_\allowbreak attention} Mosaic FlashAttention~\cite{Dao2022flashattention} custom call. Because Mosaic tiles queries in multiples of 128 to feed the $128 \times 128$ MXU, single-token decode ($q\_len = 1$) zero-pads queries from $[B, H_q, 1, D]$ to $[B, H_q, 128, D]$ and pads KV lengths to multiples of 128 or 256, wasting $99.2\%$ ($127/128$) of MXU rows while consuming $46.4\%$ to $70.8\%$ of active TensorCore time.
  \item \textbf{Python-integer guard breaks in Hugging Face \texttt{Static\allowbreak Cache}:} In \texttt{transformers 5.17.0}, sliding-window cache layers (\texttt{Static\allowbreak Sliding\allowbreak Window\allowbreak Layer}) increment a Python integer \texttt{cumulative\_\allowbreak length} on every decode step, invalidating TorchDynamo guards and shattering one compiled decode step on \texttt{Gemma-4-E2B} into $3{,}408$ eager \texttt{tt\_\allowbreak jit\_*} micro-modules ($77.17$\,ms/step, $88.1\%$ TensorCore idle).
  \item \textbf{Multi-gigabyte vocabulary logit and per-layer embedding materialization:} Standard causal LM training materializes full \texttt{bf16} logits $[B \cdot S, V]$ plus \texttt{fp32} softmax gradients ($6 \cdot B \cdot S \cdot V$ bytes, reaching $3.0$\,GiB at $B \cdot S = 2{,}048, V = 262{,}144$~\cite{Wijmans2025cut,Hsu2024liger}), while \texttt{Gemma-4-E2B}'s 35 Per-Layer Embedding (PLE) tables allocate $4.48$\,GiB of dense gradient scatter buffers during full-graph backward passes.
\end{itemize}

\section{HLO-Boundary-Aware Bi-Level Optimization}
\label{sec:method}

Because custom-call boundaries penalize some operator families while leaving other graph bottlenecks unaddressed, whole-model TPU optimization cannot rely on isolated kernel replacement alone. We therefore decouple graph-boundary selection from kernel synthesis in a bi-level framework (illustrated end-to-end in Figure~\ref{fig:staircase_k01}). Section~\ref{sec:formulation} formalizes the coupled optimization objective, Section~\ref{sec:selector} defines the XProf-driven outer selector and its boundary-pruning gates, and Section~\ref{sec:inner_k01} presents the inner LLO-guided Pallas synthesis loop for surviving VMEM targets.

\subsection{Bi-Level Problem Formulation}
\label{sec:formulation}

Let $G$ denote a compiled whole-model graph partitioned into five candidate operator families $\mathcal{F} = \{\texttt{mlp\_gated},\allowbreak\ \texttt{rmsnorm},\allowbreak\ \texttt{decode\_sdpa},\allowbreak\ \texttt{lm\_head\_ce},\allowbreak\ \texttt{ple\_embedding\_bwd}\}$. For each family $f \in \mathcal{F}$, a binary decision $z_f \in \{0, 1\}$ determines whether $f$ is intercepted by a specialized transformation ($z_f = 1$) or left to native XLA fusion ($z_f = 0$), forming an outer boundary policy $\mathbf{z} \in \{0, 1\}^{|\mathcal{F}|}$. For each active Pallas target, $\theta_f \in \Theta_f$ denotes its inner microarchitectural configuration (block dimensions, VMEM staging buffers, pipeline schedule, and VREG unrolling). Given workload regime $r \in \{\text{prefill}, \text{decode}, \text{train}\}$ and HBM capacity $M_{\text{cap}}$, we solve:
\begin{align}
  \min_{\mathbf{z} \in \{0,1\}^{|\mathcal{F}|}} \quad & T_{\text{step}}\!\left(G(\mathbf{z}, \boldsymbol{\theta}^*(\mathbf{z})); r\right) + \lambda_r \, M_{\text{peak}}\!\left(G(\mathbf{z}, \boldsymbol{\theta}^*(\mathbf{z})); r\right) \nonumber \\
  \text{s.t.} \quad & M_{\text{peak}} \le M_{\text{cap}}, \quad \text{VMEM}_{\text{scoped}}(\theta_f^*) \le V_{\text{limit}}, \nonumber \\
  & \mathcal{D}_{\text{parity}}\!\left(G(\mathbf{z}, \boldsymbol{\theta}^*), G(\mathbf{0})\right) \le \varepsilon_r, \nonumber \\
  \text{where} \quad & \theta_f^* = \arg\min_{\theta_f \in \Theta_f} T_{\text{paired}}(f, \theta_f). \label{eq:bilevel}
\end{align}
Critically, whole-model step time $T_{\text{step}}(G(\mathbf{z}, \boldsymbol{\theta}^*(\mathbf{z})))$ is non-separable in $\mathbf{z}$: although $\boldsymbol{\theta}^*(\mathbf{z}) = \{\theta_f^* : z_f = 1\}$ tunes each inner kernel independently on its paired harness, setting $z_f = 1$ introduces a graph-dependent boundary cost $\Delta T_{\text{boundary}}(f, G(\mathbf{z}_{-f}))$ from severed XLA fusions, \texttt{T(8,128)}$\leftrightarrow$\texttt{T(16,128)} retiling copies, and shared VMEM contention with other active custom calls in $\mathbf{z}_{-f}$. Latency-bound inference ($r \in \{\text{prefill}, \text{decode}\}$) sets $\lambda_r = 0$, whereas memory-constrained training ($r = \text{train}$) sets $\lambda_{\text{train}} > 0$ to exchange within-noise step-time slack for multi-gigabyte HBM relief.

\subsection{Structural HLO Signatures and Pruning Gates}
\label{sec:selector}

Compiling and timing all $2^{|\mathcal{F}|}$ combinations per architecture is prohibitively expensive under full-graph XLA compilation. To prune dominated policies before compilation, \texttt{autokernel}'s outer selector constructs a compact structural feature vector $\sigma_f$ for each family $f \in \mathcal{F}$ from a single 3-step baseline XProf \texttt{get\_hlo\_stats} capture paired with a static PyTorch module census:
\begin{equation}
  \sigma_f = \bigl(s_f, \; \kappa_f, \; c_f, \; m_f, \; \rho_f^{\text{pad}}, \; \tau_f^{\text{tile}}, \; B_f^{\text{hbm}}\bigr).
\end{equation}
Here $s_f \in [0, 100]$ is active TensorCore self-time share (excluding \texttt{IDLE} and child sub-ops), $\kappa_f \in \{0, 1\}$ indicates whether $f$ resides inside an XLA \texttt{kOutput} (\texttt{convolution}) fusion, $c_f$ is dynamic HLO op count, and $m_f$ is PyTorch submodule count (yielding fragmentation ratio $\phi_f = c_f / \max(1, m_f)$). The remaining three terms quantify hardware boundary hazards: $\rho_f^{\text{pad}} = 128 / \max(1, q\_len)$ measures Mosaic decode query-padding waste, $\tau_f^{\text{tile}} \in \{1.0, 2.0\}$ captures the HBM sublane retiling factor (\texttt{T(16,128)} custom-call output vs.\ XLA's \texttt{T(8,128)} when $B \cdot S \ge 16$, versus $1.0$ in VMEM-resident $S=1$ decode), and $B_f^{\text{hbm}}$ estimates materialized HBM buffer volume ($6 \cdot B \cdot S \cdot V$ bytes for training logits plus \texttt{fp32} gradients).

\begin{algorithm}[t]
\caption{HLO-Boundary-Aware Outer Selector (\texttt{plan\_outer\_search})}
\label{alg:selector}
\footnotesize
\begin{algorithmic}[1]
\Require Baseline XProf HLO signatures $\{\sigma_f\}_{f \in \mathcal{F}}$, regime $r \in \{\text{prefill}, \text{decode}, \text{train}\}$, mode $m = \texttt{compile}$, threshold $s_{\min} = 1.5\%$
\Ensure Ordered outer policy $\mathcal{P} = \{(f, \text{action}_f, \text{score}_f)\}$
\State $\mathcal{P} \gets \emptyset$
\For{each signature $\sigma_f = (s_f, \kappa_f, c_f, m_f, \rho_f^{\text{pad}}, \tau_f^{\text{tile}}, B_f^{\text{hbm}})$}
  \If{$m = \texttt{compile}$ \textbf{and} $\kappa_f = \text{True}$} \Comment{Rule 1: Epilogue gate (\texttt{H1})}
    \State $\mathcal{P} \gets \mathcal{P} \cup \{(f, \texttt{prune\_epilogue}, -100)\}$; \textbf{continue}
  \EndIf
  \If{$m = \texttt{compile}$ \textbf{and} $f = \texttt{rmsnorm}$ \textbf{and} $\tau_f^{\text{tile}} \ge 1.5$} \Comment{Rule 1b: Layout gate}
    \State $\bar{s}_f \gets s_f / \max(1, m_f)$; \quad $\phi_f \gets c_f / \max(1, m_f)$
    \If{\textbf{not} $(r = \text{train} \land \bar{s}_f \ge 0.045\% \land \phi_f \ge 4.0)$}
      \State $\mathcal{P} \gets \mathcal{P} \cup \{(f, \texttt{prune\_layout\_mismatch}, -50)\}$; \textbf{continue}
    \EndIf
  \EndIf
  \If{$f = \texttt{decode\_sdpa}$} \Comment{Rule 2: $128\times$ Q-padding gate}
    \If{$\rho_f^{\text{pad}} \ge 8.0$ \textbf{and} $s_f \ge s_{\min}$}
      \State $\text{score}_f \gets 1.125 s_f + 0.1 \min(\rho_f^{\text{pad}}, 128)$
      \State $\mathcal{P} \gets \mathcal{P} \cup \{(f, \texttt{select}, \text{score}_f)\}$
    \Else
      \State $\mathcal{P} \gets \mathcal{P} \cup \{(f, \texttt{skip\_low\_impact}, 0)\}$
    \EndIf
    \State \textbf{continue}
  \EndIf
  \State $\text{frag}_{\text{dec}} \gets (f = \texttt{rmsnorm} \land r = \text{decode} \land c_f \ge 100 \land \phi_f \ge 1.5)$
  \If{\textbf{not} $\text{frag}_{\text{dec}}$ \textbf{and} $s_f < s_{\min}$ \textbf{and} $B_f^{\text{hbm}} < 1024$\,MiB} \Comment{Rule 3}
    \State $\mathcal{P} \gets \mathcal{P} \cup \{(f, \texttt{skip\_low\_impact}, s_f)\}$; \textbf{continue}
  \EndIf
  \If{$f = \texttt{lm\_head\_ce}$ \textbf{and} $(r \neq \text{train} \lor B_f^{\text{hbm}} < 64\,\text{MiB})$}
    \State $\mathcal{P} \gets \mathcal{P} \cup \{(f, \texttt{skip\_low\_impact}, 0)\}$; \textbf{continue}
  \EndIf
  \State $\text{score}_f \gets \textsc{PriorityScore}(\sigma_f, r)$ \Comment{Rule 4: Time + HBM relief}
  \State $\mathcal{P} \gets \mathcal{P} \cup \{(f, \texttt{select}, \text{score}_f)\}$
\EndFor
\State \Return $\mathcal{P}$ sorted by descending $\text{score}_f$
\end{algorithmic}
\end{algorithm}

Algorithm~\ref{alg:selector} (\texttt{plan\_outer\_search}) applies four deterministic rules to map baseline signatures to an ordered policy:
\begin{enumerate}
  \item \textbf{Rule 1 (Epilogue-Preservation Gate, labeled \texttt{H1} in Figure~\ref{fig:paradox}):} Under compiled execution, any family residing inside a \texttt{kOutput} fusion ($\kappa_f = \text{True}$, notably \texttt{mlp\_\allowbreak gated} SwiGLU/GeGLU) is pruned immediately (\texttt{prune\_\allowbreak epilogue}). Preserving XLA's MXU epilogue avoids both compile-time \texttt{e1001} VMEM overflows and extra HBM projection traffic.
  \item \textbf{Rule 1b (HBM Layout-Amortization Gate):} When activations reside in HBM ($\tau_{\texttt{rmsnorm}}^{\text{tile}} \ge 1.5$, i.e., $B \cdot S \ge 16$), replacing native \texttt{kLoop} RMSNorm with a 2D Pallas custom call incurs \texttt{T(8,128)}$\leftrightarrow$\allowbreak\texttt{T(16,128)} retiling at every module boundary ($m_f$ in inference, $2 m_f$ in training). Rule~1b therefore prunes \texttt{rmsnorm} in all HBM-resident prefill graphs and retains it in training only when per-module active share $\bar{s}_f \ge 0.045\%$ and backward fragmentation $\phi_f \ge 4.0$ are large enough to amortize boundary retiling, separating \texttt{Qwen3-4B} training ($\bar{s}=0.055\%, \phi=6.78\times$) from \texttt{Gemma-4-E2B} ($\bar{s}=0.036\%$) and held-out \texttt{Llama-3.2-3B} ($\bar{s}=0.011\%$). In $S=1$ decode ($\tau^{\text{tile}} = 1.0$), activations fit in VMEM \texttt{S(1)} with matching \texttt{T(8,128)} tiles, so \texttt{rmsnorm} passes directly when $c_f \ge 100$ and $\phi_f \ge 1.5$.
  \item \textbf{Rule 2 (Decode Padding Gate):} When $\rho_{\texttt{decode\_sdpa}}^{\text{pad}} \ge 8.0$ and $s_f \ge 1.5\%$, the selector prioritizes bypassing Mosaic FlashAttention with unpadded GQA contractions (\texttt{K3}). Because removing Mosaic FlashAttention also frees on-chip VMEM across every layer, our compiled decode deployment policy (\texttt{AK\_gated}) co-activates \texttt{K1+K3} whenever \texttt{K3} is selected, capturing the super-additive VMEM benefit even on shallower checkpoints whose standalone \texttt{rmsnorm} count falls below $c_f = 100$ (Section~\ref{sec:eval_ablation}).
  \item \textbf{Rules 3--4 (Low-Impact Filter and Joint Time--HBM Scoring):} Remaining candidates below $1.5\%$ active share and $1{,}024$\,MiB HBM materialization are skipped. Training-only \texttt{lm\_\allowbreak head\_\allowbreak ce} ($0.45 s_f + 0.875 B_f^{\text{hbm}} / 256$) and \texttt{ple\_\allowbreak embedding\_\allowbreak bwd} ($0.90 s_f + B_f^{\text{hbm}} / 512$) are scored jointly by expected TensorCore time and HBM relief.
\end{enumerate}

\begin{figure*}[t]
  \centering
  \includegraphics[width=\textwidth]{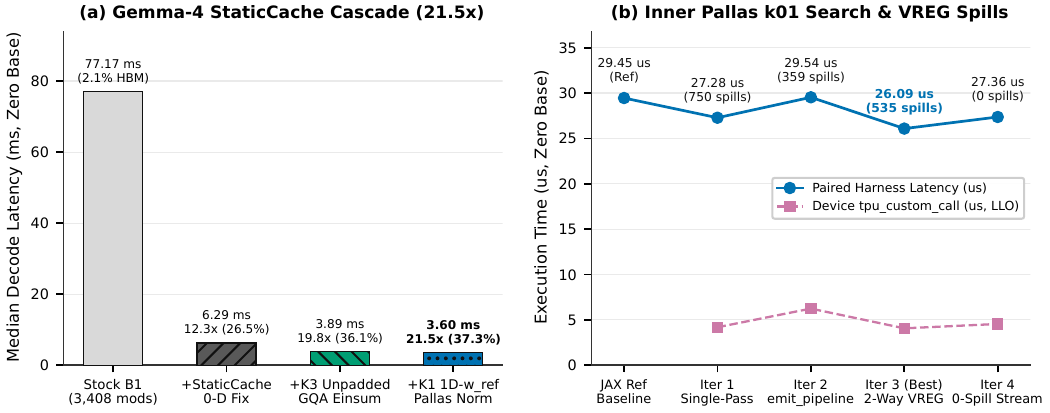}
  \caption{End-to-end bi-level optimization staircase and inner LLO kernel search on Cloud TPU v7x. \textbf{(a)} On \texttt{google/gemma-4-E2B-it} \texttt{StaticCache} decode ($B=8, \text{KV}=512$), repairing the Python-int cache counter collapses $3{,}408$ eager micro-modules/step into a single compiled HLO module ($77.17 \rightarrow 6.29$\,ms, $12.26\times$), unpadded GQA decode attention (\texttt{K3}) eliminates $128\times$ query padding ($6.29 \rightarrow 3.89$\,ms, $19.84\times$), and 1D-weight Pallas RMSNorm (\texttt{K1}) reaches $3.60$\,ms ($21.47\times$ cumulative, $37.3\%$ HBM roofline). \textbf{(b)} Four-iteration inner LLO trajectory for \texttt{k01} (\texttt{[4, 512, 1536] bf16}): Iteration~3 ($535$ VREG spills, $4.064\,\mu$s device custom-call, $26.09\,\mu$s paired harness) outperforms zero-spill Iteration~4 ($4.546\,\mu$s, $27.37\,\mu$s) because eliminating spills doubles \texttt{VECTOR\_UNPACK} instructions ($775 \rightarrow 1{,}541$).}
  \Description{Panel (a) shows Gemma-4-E2B StaticCache decode latency dropping 21.47x from 77.17 ms to 3.60 ms across three interventions; Panel (b) shows the 4-iteration Pallas RMSNorm trajectory where Iteration 3 (535 VREG spills, 26.09 us) outperforms zero-spill Iteration 4 (27.37 us).}
  \label{fig:staircase_k01}
\end{figure*}

\subsection{Inner LLO-Guided Pallas Kernel Synthesis (\texttt{k01})}
\label{sec:inner_k01}

When the outer selector approves a VMEM-resident Pallas target such as \texttt{rmsnorm} (\texttt{K1}), the inner synthesis loop optimizes tile dimensions, pipelining, and register layout using XProf Low-Level Optimizer (LLO) instruction-bundle telemetry (\texttt{get\_\allowbreak llo\_\allowbreak analysis}). Table~\ref{tab:k01} and Figure~\ref{fig:staircase_k01}(b) trace this four-iteration search on \texttt{Gemma4RMSNorm} (\texttt{bf16 [4, 512, 1536]}) against a verified JAX \texttt{bf16}$\rightarrow$\texttt{fp32} baseline ($29.455\,\mu$s paired harness).

\begin{table}[t]
  \caption{Inner LLO-guided Pallas Mosaic TPU 7x synthesis trajectory (\texttt{k01}, shape \texttt{[4, 512, 1536] bf16}). Controlled VMEM spilling (\texttt{Iter 3}) outperforms zero VREG spills (\texttt{Iter 4}).}
  \label{tab:k01}
  \centering
  \scriptsize
  \setlength{\tabcolsep}{2.3pt}
  \begin{tabular}{@{}llrrrrr@{}}
    \toprule
    \textbf{Stage} & \textbf{Strategy / Tile} & \textbf{Paired} & \textbf{Speedup} & \textbf{Custom} & \textbf{VALU} & \textbf{VREG} \\
    & \textbf{Config} & \textbf{($\mu$s)} & & \textbf{($\mu$s)} & \textbf{Util.} & \textbf{Spills} \\
    \midrule
    Base & JAX \texttt{bf16}$\rightarrow$\texttt{fp32} & $29.46$ & $1.000\times$ & -- & -- & -- \\
    Iter 1 & VMEM 1-pass $(512, 64)$ & $27.28$ & $1.080\times$ & $4.183$ & $90.9\%$ & $750$ \\
    Iter 2 & \texttt{emit\_pipeline} $(256, 8)$ & $29.54$ & $0.979\times$ & $6.240$ & $47.2\%$ & $359$ \\
    \textbf{Iter 3} & \textbf{2-way VREG + FP32 $w$} & $\mathbf{26.09}$ & $\mathbf{1.139\times}$ & $\mathbf{4.064}$ & $\mathbf{95.0\%}$ & $\mathbf{535}$ \\
    Iter 4 & 0-spill \texttt{stream\_vmem} & $27.37$ & $1.092\times$ & $4.546$ & $94.6\%$ & $0$ \\
    \bottomrule
  \end{tabular}
\end{table}

Two generalizable TPU v7x microarchitecture lessons emerge from this LLO trajectory:
\begin{enumerate}
  \item \textbf{Implicit BlockSpec DMA beats nested pipelining on sub-MiB tiles:} Replacing implicit BlockSpec staging with explicit \texttt{pltpu.HBM} inputs and \texttt{pltpu.emit\_\allowbreak pipeline} (\texttt{BLOCK\_M=256,\allowbreak\ SUB\_M=8} in Iteration~2) caused Mosaic to emit $5{,}904$ redundant VMEM$\rightarrow$VMEM vector load/store ops, collapsing VALU utilization to $47.2\%$ and regressing device latency to $6.240\,\mu$s.
  \item \textbf{Controlled VREG spilling beats recomputing \texttt{bf16} unpacks:} Iteration~3 accumulates squared values across two independent 128-lane VREG accumulators over \texttt{H\_CHUNK=256} (\texttt{BLOCK\_M=512,\allowbreak\ SUB\_M=64}), achieving $95.04\%$ static VALU utilization and $4.064\,\mu$s device execution despite $535$ VREG spills ($2.09$\,MiB to on-chip VMEM). Eliminating all spills in Iteration~4 required streaming \texttt{bf16} tiles from VMEM twice (once for variance, once for scaling), which doubled \texttt{VECTOR\_\allowbreak UNPACK} instructions ($775 \rightarrow 1{,}541$), broke 160 fused multiply-adds, expanded VLIW bundles by $28\%$, and slowed execution by $11.9\%$ ($4.546\,\mu$s).
\end{enumerate}

\section{System Design: \texttt{autokernel}}
\label{sec:system}

We implement our bi-level optimization framework as \texttt{autokernel} (v0.3.2), a self-contained Python library for \texttt{torch\_\allowbreak tpu} that applies graph-level repairs, algebraic rewrites, and Pallas kernels without modifying Hugging Face \texttt{transformers} source code. Following our boundary-cost principle, the system routes surviving bottlenecks to three mechanism classes ordered from zero custom-call boundary overhead to explicit VMEM synthesis.

\subsection{Graph and Dispatch Repairs}
\label{sec:sys_graph}

\paragraph{Branchless StaticCache Compilation.}
Sliding-window cache layers in \texttt{transformers 5.17.0} (\texttt{Static\allowbreak Sliding\allowbreak Window\allowbreak Layer}) increment a Python integer \texttt{cumulative\_\allowbreak length} on every decode token, breaking TorchDynamo guards and fragmenting compiled decode on \texttt{Gemma-4-E2B} into $3{,}408$ eager micro-modules per step. Our cache patch replaces the Python integer with a persistent 0-D on-device tensor and branch-free \texttt{torch.minimum}/\allowbreak\texttt{torch.clamp} index arithmetic, collapsing the entire decode step into a single compiled HLO executable (Figure~\ref{fig:staircase_k01}(a)).

\paragraph{FP32-Score Unpadded GQA Decode (K3).}
Because \texttt{torch\_tpu} lowers single-token \texttt{scaled\_\allowbreak dot\_\allowbreak product\_\allowbreak attention} to $128\times$-padded Mosaic FlashAttention, \texttt{K3} registers an \texttt{"autokernel\_tpu"} attention backend in \texttt{transformers}' attention and mask registries. For $q\_len > 1$ (prefill and training), \texttt{K3} delegates directly to native Mosaic FlashAttention; for $q\_len = 1$ (decode), it reshapes queries into grouped-query heads $[B, H_{kv}, G, 1, D]$~\cite{Ainslie2023training} without KV replication (\texttt{repeat\_kv}) and evaluates exact unpadded \texttt{einsum} contractions inside native XLA. Because architectures such as \texttt{Gemma-4-E2B} use unscaled QK-normed attention (\texttt{scaling = 1.0}, $D \in \{256, 512\}$) whose pre-softmax scores reach $|Q K^\top| \approx 300$ (where the \texttt{bf16} unit in the last place is $2.0$ and \texttt{bf16} \texttt{einsum} degrades 128-step greedy agreement to $72.7\%$), \texttt{K3} upcasts $Q$ and $K$ to \texttt{float32} for score accumulation while keeping value contractions in \texttt{bf16}, matching FlashAttention's internal \texttt{fp32} VREG precision ($97.66\%$ to $99.22\%$ 128-step agreement).

\paragraph{Zero-Graph-Break Input Embedding Boundary.}
On models with unscaled \texttt{nn.Embedding} (\texttt{Qwen3-4B}, \texttt{Llama-3.2-3B}) at $B \cdot S = 1{,}024$, passing \texttt{embed\_\allowbreak tokens} directly from an HLO \texttt{gather} into a layer-0 Pallas custom call triggers an XLA buffer-aliasing defect on \texttt{tpu7x} that corrupts activations ($\text{val\_ppl} > 10^5$). Attaching a non-persistent 0-D device scale buffer ($1.0$) to unscaled embeddings inserts a single \texttt{aten.mul} node that materializes a clean TensorCore input buffer while preserving \texttt{fullgraph=\allowbreak True} compilation and exact \texttt{state\_\allowbreak dict} serialization; pre-scaled embeddings (\texttt{Gemma-4}) require no guard.

\subsection{Algebraic Memory Reductions}
\label{sec:sys_algebraic}

\paragraph{Token- and Vocab-Chunked Scan Cross-Entropy (K2).}
Writing fused linear cross-entropy as a 2D Pallas kernel forces the vocabulary size $V$ to factorize cleanly into large power-of-two tiles, causing severe throughput collapse on prime-factorized vocabularies such as \texttt{Qwen3-4B} ($V = 151{,}936 = 128 \times 1{,}187$). Instead, \texttt{K2} implements chunked linear cross-entropy as an XLA-compiled \texttt{jax.lax.scan} loop over token blocks ($c = 512$ or $128$) with inner online log-sum-exp vocabulary chunking (up to $32{,}768$ columns per step), optional \texttt{Gemma-4} logit softcapping $z \leftarrow \text{cap} \cdot \tanh(z / \text{cap})$~\cite{Team2026gemma}, exact boolean-masked \texttt{ignore\_\allowbreak index = -100} denominator normalization, and a weight-gradient gate that skips $dW$ accumulation when \texttt{lm\_head} is frozen under LoRA. Because \texttt{jax.lax.scan} lowers to native HLO \texttt{while} loops containing standard MXU \texttt{dot} fusions, XLA sustains full MXU throughput across arbitrary vocabularies without materializing $[B \cdot S, V]$ logits or \texttt{fp32} softmax gradients in HBM.

\paragraph{Per-Layer Embedding Freeze (K4).}
Architectures with Per-Layer Embeddings (\texttt{Gemma-4-E2B}'s 35 PLE tables) allocate $4.48$\,GiB of dense scatter-add gradient buffers when PLE parameters are trainable in full-graph backward passes. \texttt{K4} freezes \texttt{embed\_\allowbreak tokens\_\allowbreak per\_\allowbreak layer} during full-parameter or head-frozen fine-tuning to reclaim that HBM footprint; under standard LoRA, where base embedding tables are already frozen, \texttt{K4} is a no-op and HBM savings come solely from \texttt{K2}.

\subsection{VMEM-Resident Pallas Kernels}
\label{sec:sys_pallas}

\paragraph{1D-Weight FP32-Staged Paired Pallas RMSNorm (K1).}
Reshaping 1D RMSNorm scale weights $w \in \mathbb{R}^H$ to $[1, H]$ outside Pallas to satisfy 2D block specs causes XLA to emit $227$ standalone \texttt{reshape} ops consuming $477.14\,\mu$s ($7.36\%$ of active decode time, $5.75\times$ longer than the $82.94\,\mu$s Pallas kernel execution itself). To eliminate this formatting overhead, all four forward and backward RMSNorm kernels (including fused residual variants and unscaled \texttt{Gemma-4} V-norm) accept native 1D \texttt{pl.BlockSpec\allowbreak((d,), lambda i: (0,))} operands, reducing weight-reshape overhead to $0$ ops ($0.00\,\mu$s). Because Mosaic on \texttt{tpu7x} (\texttt{jax 0.11.2}, \texttt{libtpu 0.0.50}) forbids sublane broadcasting of 1D packed \texttt{bf16} VMEM references, \texttt{K1} unconditionally stages the 1D weight vector into a \texttt{pltpu.VMEM\allowbreak((d,), jnp.float32)} scratch buffer once in the kernel prologue and multiplies in \texttt{fp32} before a single terminal \texttt{bf16} downcast. All forward and backward \texttt{jax\_op} primitives are pre-registered prior to \texttt{torch.compile} so AOTAutograd traces the backward pass without schema-inference graph breaks.

\paragraph{2D VMEM-Tiled MLP Control (NEG-Tiled).}
To test epilogue severance cleanly without confounding from compile-time scoped-VMEM exhaustion (\texttt{e1001}), \texttt{autokernel} also includes a 2D VMEM-tiled Pallas SwiGLU/GeGLU forward--backward VJP kernel (\texttt{NEG\_tiled}) whose static block sizes $(\text{block\_m} \times \text{block\_n})$ fit strictly inside TPU v7x's $65{,}472$\,KiB scoped VMEM across all models and regimes.

\section{Experimental Methodology}
\label{sec:methodology}

\subsection{Hardware, Runtime Stack, and Pretrained Models}
\label{sec:setup}

All experiments execute on a single Google Cloud TPU v7x core ($94.74$\,GiB usable HBM, $3{,}433.23$\,GiB/s peak HBM bandwidth, $1{,}028.75$\,TFLOP/s \texttt{bf16} peak, $279.085$\,FLOP/byte ridge point, $65{,}472$\,KiB merged scoped VMEM)~\cite{CloudTpu7xDocs2026}. The software stack runs \texttt{torch 2.13.0+cpu}, native \texttt{torch\_tpu 0.2.0} (\texttt{torch.device("tpu")}), \texttt{jax 0.11.2}, \texttt{libtpu 0.0.50}, \texttt{transformers 5.17.0}, \texttt{openxla/tokamax}~\cite{OpenXlaTokamax2026} pinned to \texttt{jax 0.11.2}, and \texttt{xprof 2.24.2}. Unit correctness across CPU reference mocks and TPU lowering invariants is verified by $57/57$ automated \texttt{pytest} regression tests.

\begin{table}[t]
  \caption{Architectural census of evaluated Hugging Face \texttt{.safetensors} checkpoints and compiler baselines (\texttt{B0}: \texttt{DeferAndFuse}, \texttt{B1}: \texttt{torch.compile}, \texttt{B2}: \texttt{scoped\_vmem\_limit\_kib=61440}) on Cloud TPU v7x. $^\S$Stateless decode (no KV cache).}
  \label{tab:models_baselines}
  \centering
  \scriptsize
  \setlength{\tabcolsep}{2.6pt}
  \begin{tabular}{@{}lrrr@{}}
    \toprule
    \textbf{Attribute / Baseline} & \textbf{\texttt{Gemma-4}} & \textbf{\texttt{Qwen3-4B}} & \textbf{\texttt{Llama-3.2}*} \\
    \midrule
    Text parameters & $4.63$B & $4.02$B & $3.21$B \\
    Transformer layers & $35$ (hetero.) & $36$ (dense) & $28$ (dense) \\
    Attention ($H_q{:}H_{kv}, D$) & $8{:}4$, $256/512$ & $32{:}8$, $128$ & $24{:}8$, $128$ \\
    RMSNorm modules ($H$) & $242$ ($256..1536$) & $145$ ($128,2560$) & $57$ ($3072$) \\
    Vocab $V$ (softcap) & $262{,}144$ ($30.0$) & $151{,}936$ (none) & $128{,}256$ (none) \\
    LoRA modules / params & $205$ / $24.16$M & $252$ / $33.03$M & $196$ / $24.31$M \\
    \midrule
    Prefill $(4,512)$ \texttt{B0}$\to$\texttt{B1} (ms) & $56.27 \rightarrow 18.82$ & $39.94 \rightarrow 32.20$ & $\rightarrow 24.96$ \\
    Decode$^\S$ $(8,1)$ \texttt{B0}$\to$\texttt{B1} (ms) & $35.57 \rightarrow 4.34$ & $\rightarrow 11.43$ & -- \\
    Train $(2,512)$ \texttt{B0}$\to$\texttt{B1} (ms) & $238.89 \rightarrow 47.62$ & $143.93 \rightarrow 67.93$ & -- \\
    Train $(2,512)$ \texttt{B2} $60$\,MiB (ms) & $55.39$ ($+16.3\%$) & $73.28$ ($+7.9\%$) & -- \\
    \bottomrule
  \end{tabular}
\end{table}

Table~\ref{tab:models_baselines} summarizes the three authentic Hugging Face \texttt{.safetensors} checkpoints evaluated on packed \texttt{Salesforce/wikitext} (\texttt{wikitext-2-raw-v1}~\cite{Merity2017pointer}, using model-valid \texttt{bos\_token\_id = 2} packing on instruction-tuned \texttt{Gemma-4} to avoid mid-sequence turn-termination tokens):
\begin{itemize}
  \item \textbf{\texttt{google/gemma-4-E2B-it}}~\cite{Team2026gemma}: Primary heterogeneous architecture with 35 layers, alternating 256-dim sliding-window and 512-dim global attention (\texttt{scaling=1.0}), 242 \texttt{Gemma4RMSNorm} modules across $H \in \{256, 512, 1536\}$, 35 Per-Layer Embeddings, 20 double-wide GeGLU MLPs, and a $262{,}144$-token softcapped vocabulary.
  \item \textbf{\texttt{Qwen/Qwen3-4B}}~\cite{Yang2025qwen}: Dense control architecture with 36 layers, QK-normed $32{:}8$ GQA ($D=128$), 145 \texttt{Qwen3RMSNorm} modules across $H \in \{128, 2560\}$, uniform SwiGLU MLPs, and a prime-factorized $151{,}936$-token vocabulary ($128 \times 1{,}187$).
  \item \textbf{\texttt{unsloth/Llama-3.2-3B-Instruct}}~\cite{Grattafiori2024llama}: Held-out generalization architecture with 28 SwiGLU layers, $24{:}8$ GQA ($D=128$), 57 \texttt{LlamaRMSNorm} modules ($H=3072$), and a $128{,}256$-token vocabulary. No selector thresholds or kernel tile sizes were tuned on \texttt{Llama-3.2-3B}.
\end{itemize}

\subsection{Baselines and Isolation Protocol}
\label{sec:baselines}

We evaluate two \texttt{autokernel} policies, \textbf{\texttt{AK\_gated}} (which prunes \texttt{K1} in HBM-resident prefill and LoRA while co-activating \texttt{K1+K3} in VMEM-resident decode) and \textbf{\texttt{AK\_full}} (which enables \texttt{K1} unconditionally and corresponds to Algorithm~\ref{alg:selector}'s selection on \texttt{Qwen3-4B} LoRA training), against six baselines and controls:
\textbf{\texttt{B0}} (\texttt{Defer\allowbreak And\allowbreak Fuse}),
\textbf{\texttt{B1}} (stock \texttt{torch.\allowbreak compile\allowbreak(backend=\allowbreak"tpu")}),
\textbf{\texttt{B2}} (\texttt{B1} with \texttt{--xla\_\allowbreak tpu\_\allowbreak scoped\_\allowbreak vmem\_\allowbreak limit\_\allowbreak kib} $\in \{49{,}152,\allowbreak\ 61{,}440\}$\,KiB),
\textbf{\texttt{B3}} (\texttt{openxla/\allowbreak tokamax}~\cite{OpenXlaTokamax2026} Mosaic TPU kernels on pretrained activations),
\textbf{\texttt{K1\_fwd}} (forward-only Pallas RMSNorm paired with AOTAutograd's decomposed backward), and
\textbf{\texttt{NEG\_tiled}} (2D VMEM-tiled Pallas SwiGLU/GeGLU VJP isolating \texttt{kOutput} severance without \texttt{e1001} OOMs).

To eliminate PJRT allocator cross-contamination, every benchmark cell executes in a fresh OS subprocess with an isolated \texttt{JAX\_\allowbreak COMPILATION\_\allowbreak CACHE\_\allowbreak DIR} and zero pre-patch eager warmup. For statistical validation on \texttt{Gemma-4-E2B} and \texttt{Qwen3-4B}, we run $N=6$ counterbalanced \texttt{AB/BA} isolated-subprocess pairs per comparison ($96$ subprocesses total), alternating \texttt{B1}$\leftrightarrow$\texttt{Candidate} order to cancel thermal and host drift, and report exact two-sided Wilcoxon signed-rank $p$-values~\cite{Wilcoxon1945individual} ($p_{\min} = (1/2)^5 = 0.03125$ at $N=6$) with 10,000-resample bootstrap $95\%$ CIs. Because the shared \texttt{tpu7x} nodepool scaled to zero immediately after completing the \texttt{Qwen3-4B} counterbalanced runs, held-out \texttt{Llama-3.2-\allowbreak 3B-\allowbreak Instruct} is evaluated through numerical parity and 100-step LoRA convergence, all 14 isolated whole-model ablations, XProf 2.24.2 hardware traces, and zero-shot outer-selector verification without $N=6$ repeated \texttt{AB/BA} trials.

\section{Empirical Evaluation}
\label{sec:eval}

Our evaluation answers five questions: whether existing compiler flags or Mosaic kernel libraries resolve the custom-call wall (Section~\ref{sec:eval_b2_b3}), whether \texttt{autokernel} preserves numerical parity and training convergence (Section~\ref{sec:eval_parity}), how individual interventions compose across 42 whole-model ablations and zero-shot transfer to held-out \texttt{Llama-3.2-3B} (Section~\ref{sec:eval_ablation}), whether latency and HBM gains hold under counterbalanced $N=6$ trials (Section~\ref{sec:eval_stats}), and what hardware counters causally explain each speedup and negative control (Section~\ref{sec:eval_xprof}).

\subsection{Compiler Flag Sweeps (\texttt{B0}, \texttt{B2}) and OpenXLA Tokamax (\texttt{B3})}
\label{sec:eval_b2_b3}

Neither XLA's scoped-VMEM flag nor OpenXLA Tokamax's Mosaic TPU kernels solve the whole-graph boundary problem. First, Table~\ref{tab:models_baselines} confirms that stock \texttt{torch.compile} (\texttt{B1}) outperforms \texttt{DeferAndFuse} (\texttt{B0}) by $1.24\times$ to $2.99\times$ on prefill, $8.20\times$ on stateless decode, and $2.12\times$ to $5.02\times$ on training, making \texttt{B1} the mandatory baseline. Raising XLA's scoped VMEM limit to $61{,}440$\,KiB (\texttt{B2}) increases \texttt{Gemma-4} prefill step latency by $5.2\%$ ($18.82 \rightarrow 19.79$\,ms) and full-training step latency by $16.3\%$ on \texttt{Gemma-4} ($47.62 \rightarrow 55.39$\,ms; $+20.5\%$ to $+23.1\%$ with custom Pallas calls) and $7.9\%$ on \texttt{Qwen3-4B} ($67.93 \rightarrow 73.28$\,ms), because reserving $60$\,MiB for custom-call scratch space starves XLA's internal unscoped VMEM allocator across surrounding MXU fusions.

\begin{table}[t]
  \caption{OpenXLA Tokamax (\texttt{B3}, \texttt{pallas\_mosaic\_tpu}) vs.\ stock \texttt{B1} and \texttt{AK\_K2} (\texttt{jax.lax.scan}, chunk $c=512$) on $2{,}048$ pretrained WikiText-2 hidden states (forward + backward).}
  \label{tab:tokamax}
  \centering
  \scriptsize
  \setlength{\tabcolsep}{2.8pt}
  \begin{tabular}{@{}lrrrrrr@{}}
    \toprule
    \textbf{Model} & \textbf{\texttt{B1}} & \textbf{\texttt{B3}} & \textbf{\texttt{AK\_K2}} & \textbf{\texttt{AK} vs.} & \textbf{\texttt{B3} Unmask} & \textbf{\texttt{B3} \texttt{-100}} \\
    \textbf{($V$, cap)} & \textbf{(ms)} & \textbf{(ms)} & \textbf{(ms)} & \textbf{\texttt{B3}} & \textbf{$|\Delta\text{Loss}|$} & \textbf{$|\Delta\text{Loss}|$} \\
    \midrule
    \texttt{Gemma-4} ($262$k, $30$) & $8.56$ & $22.67$ & $\mathbf{14.47}$ & $\mathbf{1.57\times}$ & $9.342$ & $9.410$ \\
    \texttt{Qwen3} ($152$k, none) & $6.92$ & $87.55$ & $\mathbf{9.88}$ & $\mathbf{8.86\times}$ & $<10^{-4}$ & $0.105$ \\
    \texttt{Llama-3} ($128$k, none) & $7.50$ & $24.49$ & $\mathbf{9.84}$ & $\mathbf{2.49\times}$ & $<10^{-4}$ & $0.013$ \\
    \bottomrule
  \end{tabular}
\end{table}

\begin{figure*}[t]
  \centering
  \includegraphics[width=\textwidth]{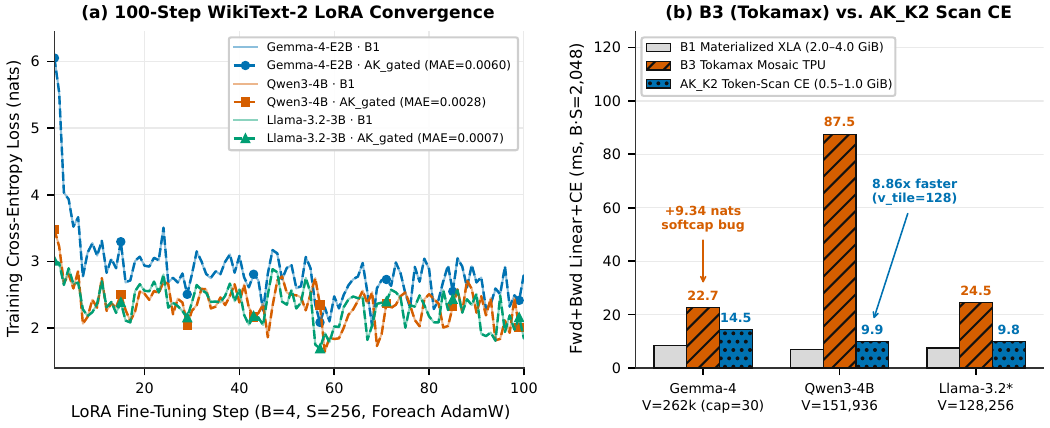}
  \caption{Multi-family LoRA training convergence and OpenXLA Tokamax (\texttt{B3}) comparison on Cloud TPU v7x. \textbf{(a)} 100-step LoRA + compiled foreach \texttt{AdamW} fine-tuning loss curves on WikiText-2 ($B=4, S=256$, $r=16, \alpha=32$) track \texttt{B1\_compile} within $0.00068$ to $0.00598$\,nats trajectory MAE across \texttt{Gemma-4-E2B}, \texttt{Qwen3-4B}, and held-out \texttt{Llama-3.2-3B-Instruct} while cutting $S=512$ peak HBM by $0.97$ to $2.99$\,GiB. \textbf{(b)} Forward+backward linear cross-entropy latency on $2{,}048$ pretrained hidden states: \texttt{AK\_K2} (\texttt{jax.lax.scan}) runs $1.57\times$ to $8.86\times$ faster than \texttt{openxla/tokamax}'s Mosaic TPU kernel while matching \texttt{B1} loss to $<10^{-5}$\,nats under both logit softcapping and \texttt{-100} prompt masking.}
  \Description{Panel (a) shows 100-step LoRA loss curves matching B1 within 0.0007 to 0.0060 nats MAE across all three models; Panel (b) shows AK\_K2 outperforming OpenXLA Tokamax by 1.57x to 8.86x while avoiding softcapping and prompt-masking loss errors.}
  \label{fig:lora_tokamax}
\end{figure*}

Second, Table~\ref{tab:tokamax} and Figure~\ref{fig:lora_tokamax}(b) compare \texttt{B3} (\texttt{openxla/tokamax}) against \texttt{B1} and \texttt{AK\_K2} on $B \cdot S = 2{,}048$ real WikiText-2 hidden states and pretrained \texttt{lm\_head} weights. Because \texttt{jax 0.11.2} removed \texttt{pl.BufferedRef}, Tokamax's Mosaic TPU cross-entropy kernel must choose a vocabulary tile $v_{\text{tile}}$ that evenly divides $V$. On \texttt{Qwen3-4B}, $V = 151{,}936 = 2^7 \times 1{,}187$ forces $v_{\text{tile}} = 128$, making \texttt{B3} $12.65\times$ slower than \texttt{B1} ($87.55$ vs.\ $6.92$\,ms) and $8.86\times$ slower than \texttt{AK\_K2} ($9.88$\,ms). By chunking along the token axis via \texttt{jax.lax.scan}, \texttt{AK\_K2} remains independent of $V$'s factorization while shrinking the working logit buffer $4\times$ ($2{,}374 \rightarrow 593.5$\,MiB; $8\times$ at $c=256$). Furthermore, Tokamax omits logit softcapping ($+9.342$\,nats error on \texttt{Gemma-4-E2B}) and miscomputes mean denominators under \texttt{ignore\_index = -100} prompt masking ($+0.105$\,nats on \texttt{Qwen3-4B}, $+0.013$\,nats on \texttt{Llama-3.2-3B}), whereas \texttt{AK\_K2} matches \texttt{B1} within $4 \times 10^{-6}$\,nats across all six checks.

\subsection{Numerical Parity and 100-Step LoRA Convergence}
\label{sec:eval_parity}

\begin{table*}[t]
  \caption{Numerical parity across 128 WikiText-2 validation sequences ($S=256$, $32{,}640$ target tokens), 128-step \texttt{StaticCache} greedy decode ($B=1, \text{KV}: 128 \rightarrow 256$), and 100-step LoRA + compiled foreach \texttt{AdamW} fine-tuning ($B=4, S=256$, $r=16, \alpha=32$). Bold marks the deployed policy per task (matching Table~\ref{tab:suite2}: \texttt{AK\_full} on \texttt{Qwen3-4B} LoRA, \texttt{AK\_gated} elsewhere, including \texttt{K1+K3} co-activation on \texttt{Llama-3.2}* decode).}
  \label{tab:suite1}
  \centering
  \footnotesize
  \setlength{\tabcolsep}{4.8pt}
  \begin{adjustbox}{max width=\textwidth}
  \begin{tabular}{@{}llrrrrrrr@{}}
    \toprule
    \textbf{Model} & \textbf{Policy} & \textbf{Prefill} & \textbf{Prefill} & \textbf{128-Step Decode} & \textbf{Decode} & \textbf{LoRA Loss} & \textbf{100-Step} & \textbf{Post-LoRA \texttt{val\_ppl}} \\
    & & \textbf{\texttt{val\_ppl}} & \textbf{Top-1} & \textbf{MAE / Mean KL} & \textbf{Top-1} & \textbf{($\text{Step }1 \rightarrow 100$)} & \textbf{Traj.\ MAE} & \textbf{(Rel.\ $\Delta$ vs.\ \texttt{B1})} \\
    \midrule
    \multirow{3}{*}{\texttt{Gemma-4-E2B}}
      & \texttt{B1\_compile} & $244.3669$ & $1.0000$ & -- & -- & $6.0583 \rightarrow 2.7922$ & $0.000000$ & $14.2138$ ($0.000\%$) \\
      & \textbf{\texttt{AK\_gated}} & $\mathbf{244.3669}$ & $\mathbf{1.0000}$ & $0.1237$ / $0.00166$ & $\mathbf{0.9766}$ & $6.0506 \rightarrow 2.8131$ & $\mathbf{0.005982}$ & $\mathbf{14.3096}$ ($\mathbf{0.674\%}$) \\
      & \texttt{AK\_full} & $244.1835$ & $0.9837$ & $0.1237$ / $0.00166$ & $0.9766$ & $6.0526 \rightarrow 2.7977$ & $0.003716$ & $14.2344$ ($0.145\%$) \\
    \midrule
    \multirow{3}{*}{\texttt{Qwen3-4B}}
      & \texttt{B1\_compile} & $21.2220$ & $1.0000$ & -- & -- & $3.4775 \rightarrow 2.0550$ & $0.000000$ & $9.6189$ ($0.000\%$) \\
      & \textbf{\texttt{AK\_gated}} & $\mathbf{21.2220}$ & $\mathbf{1.0000}$ & $0.0509$ / $0.00120$ & $\mathbf{0.9922}$ & $3.4769 \rightarrow 2.0484$ & $0.002844$ & $9.6157$ ($0.033\%$) \\
      & \texttt{AK\_full} & $21.1927$ & $0.9844$ & $0.0509$ / $0.00120$ & $0.9922$ & $3.4775 \rightarrow 2.0451$ & $\mathbf{0.003103}$ & $\mathbf{9.6227}$ ($\mathbf{0.040\%}$) \\
    \midrule
    \multirow{3}{*}{\texttt{Llama-3.2-3B}*}
      & \texttt{B1\_compile} & $20.0830$ & $1.0000$ & -- & -- & $3.0082 \rightarrow 1.8419$ & $0.000000$ & $11.0416$ ($0.000\%$) \\
      & \textbf{\texttt{AK\_gated}} & $\mathbf{20.0830}$ & $\mathbf{1.0000}$ & $0.0209$ / $0.00057$ & $\mathbf{0.9922}$ & $3.0083 \rightarrow 1.8427$ & $\mathbf{0.000680}$ & $\mathbf{11.0497}$ ($\mathbf{0.074\%}$) \\
      & \texttt{AK\_full} & $20.0821$ & $0.9877$ & $0.0209$ / $0.00057$ & $0.9922$ & $3.0084 \rightarrow 1.8422$ & $0.000771$ & $11.0315$ ($0.091\%$) \\
    \bottomrule
  \end{tabular}
  \end{adjustbox}
\end{table*}

Across all three checkpoints, \texttt{autokernel} preserves inference fidelity and end-to-end LoRA convergence (Table~\ref{tab:suite1} and Figure~\ref{fig:lora_tokamax}(a)). On 128-prompt WikiText-2 prefill ($32{,}640$ evaluated target tokens), \texttt{AK\_gated} retains bit-exact validation perplexity ($0.0000$\,PPL drift, $1.0000$ top-1 token agreement, and $0.000000$ final-token KL divergence) on all three models, while \texttt{AK\_full} (applying Pallas \texttt{K1} at every layer) stays within $0.0009$ to $0.1834$\,PPL and $98.37\%$ to $98.77\%$ top-1 agreement. Across 128 sequential \texttt{StaticCache} decode steps, \texttt{AK\_gated} (\texttt{K1+K3+cache}) achieves $97.66\%$ ($125/128$, \texttt{Gemma-4}) and $99.22\%$ ($127/128$, \texttt{Qwen3-4B} and \texttt{Llama-3.2-3B}) greedy token agreement with mean KL divergence $\le 0.00166$. During 100-step LoRA adaptation ($r=16, \alpha=32$, \texttt{lr=2e-4}, compiled foreach \texttt{AdamW}), loss trajectories match \texttt{B1\_compile} within $0.00068$ to $0.00598$\,nats MAE ($\le 0.091\%$ final perplexity difference on \texttt{Qwen3-4B} and \texttt{Llama-3.2-3B}, and $0.145\%$ to $0.674\%$ on \texttt{Gemma-4-E2B}). Because \texttt{google/gemma-4-E2B-it} is a chat-tuned checkpoint evaluated on raw WikiText-2 prose without chat formatting, its initial perplexity starts high ($244.37$ on the 128-prompt prefill split and $207.95$ on the LoRA evaluation subset) before dropping $14.6\times$ to $14.21$ after 100 LoRA steps.

\subsection{Whole-Model Ablations and Zero-Shot Transfer}
\label{sec:eval_ablation}

\begin{table*}[t]
  \caption{Complete 42-cell isolated-subprocess ablation matrix on Cloud TPU v7x ($B=4, S=512$ for \texttt{prefill} and \texttt{train\_lora}; $B=4, S=1, \text{KV}=512$ for \texttt{decode\_kv}). Bold marks the deployed policy per regime (\texttt{AK\_full} on \texttt{Qwen3-4B} \texttt{train\_lora}, \texttt{AK\_gated} elsewhere; on \texttt{Llama-3.2}* \texttt{decode\_kv}, \texttt{plan\_outer\_search} selects \texttt{K3} [$1.468\times$] while \texttt{AK\_gated} co-activates \texttt{K1+K3} [$1.599\times$]). $^\dagger$Apparent inference upticks on \texttt{NEG\_tiled} arise from XLA co-scheduling while inflating hardware HBM traffic by $+25.0\%$ to $+76.2\%$ (Section~\ref{sec:eval_xprof}).}
  \label{tab:suite2}
  \centering
  \scriptsize
  \renewcommand{\arraystretch}{0.94}
  \setlength{\tabcolsep}{4.2pt}
  \begin{adjustbox}{max width=\textwidth}
  \begin{tabular}{@{}lllrrrrrrr@{}}
    \toprule
    \textbf{Regime} & \textbf{Model} & \textbf{Variant} & \textbf{Median (ms)} & \textbf{IQR (ms)} & \textbf{p95 (ms)} & \textbf{Tok/s} & \textbf{Peak HBM (GiB)} & \textbf{Speedup vs.\ \texttt{B1}} & \textbf{$\Delta$HBM (GiB)} \\
    \midrule
      \multirow{9}{*}{\texttt{prefill}} & \texttt{Gemma-4} & \textbf{\texttt{B1\_compile} (\texttt{AK\_gated})} & $\mathbf{18.902}$ & $0.446$ & $19.314$ & $\mathbf{108{,}352}$ & $\mathbf{12.533}$ & $\mathbf{1.000\times}$ & $\mathbf{+0.000}$ \\
       & \texttt{Gemma-4} & \texttt{K1\_rmsnorm} (pruned) & $19.757$ & $0.306$ & $19.939$ & $103{,}661$ & $12.532$ & $0.957\times$ & $-0.001$ \\
       & \texttt{Gemma-4} & \texttt{NEG\_tiled} (pruned) & $19.239$ & $0.460$ & $19.530$ & $106{,}451$ & $12.529$ & $0.982\times$ & $-0.004$ \\
       & \texttt{Qwen3-4B} & \textbf{\texttt{B1\_compile} (\texttt{AK\_gated})} & $\mathbf{32.218}$ & $0.253$ & $32.547$ & $\mathbf{63{,}567}$ & $\mathbf{10.135}$ & $\mathbf{1.000\times}$ & $\mathbf{+0.000}$ \\
       & \texttt{Qwen3-4B} & \texttt{K1\_rmsnorm} (pruned) & $35.403$ & $0.156$ & $35.677$ & $57{,}848$ & $10.135$ & $0.910\times$ & $+0.000$ \\
       & \texttt{Qwen3-4B} & \texttt{NEG\_tiled} (pruned) & $34.564$ & $0.346$ & $34.747$ & $59{,}253$ & $10.134$ & $0.932\times$ & $-0.001$ \\
       & \texttt{Llama-3.2}* & \textbf{\texttt{B1\_compile} (\texttt{AK\_gated})} & $\mathbf{24.964}$ & $0.587$ & $25.318$ & $\mathbf{82{,}037}$ & $\mathbf{8.293}$ & $\mathbf{1.000\times}$ & $\mathbf{+0.000}$ \\
       & \texttt{Llama-3.2}* & \texttt{K1\_rmsnorm} (pruned) & $24.251$ & $0.448$ & $24.513$ & $84{,}451$ & $8.341$ & $1.029\times$ & $+0.048$ \\
       & \texttt{Llama-3.2}* & \texttt{NEG\_tiled} (pruned) & $24.440$ & $0.461$ & $24.798$ & $83{,}796$ & $8.296$ & $1.021\times^\dagger$ & $+0.003$ \\
    \midrule
      \multirow{12}{*}{\texttt{decode\_kv}} & \texttt{Gemma-4} & \texttt{B1\_compile} (\texttt{+patch\_cache}) & $4.789$ & $0.049$ & $4.869$ & $835.3$ & $13.463$ & $1.000\times$ & $+0.000$ \\
       & \texttt{Gemma-4} & \texttt{NEG\_tiled} (pruned) & $4.720$ & $0.036$ & $4.799$ & $847.5$ & $13.463$ & $1.015\times^\dagger$ & $-0.000$ \\
       & \texttt{Gemma-4} & \textbf{\texttt{AK\_gated} (\texttt{K1+K3+cache})} & $\mathbf{4.019}$ & $0.024$ & $4.046$ & $\mathbf{995.4}$ & $\mathbf{13.458}$ & $\mathbf{1.192\times}$ & $\mathbf{-0.005}$ \\
       & \texttt{Qwen3-4B} & \texttt{B1\_compile} (\texttt{+patch\_cache}) & $11.521$ & $0.139$ & $14.593$ & $347.2$ & $9.465$ & $1.000\times$ & $+0.000$ \\
       & \texttt{Qwen3-4B} & \texttt{NEG\_tiled} (pruned) & $10.859$ & $0.264$ & $11.133$ & $368.3$ & $9.459$ & $1.061\times^\dagger$ & $-0.006$ \\
       & \texttt{Qwen3-4B} & \textbf{\texttt{AK\_gated} (\texttt{K1+K3+cache})} & $\mathbf{6.421}$ & $0.039$ & $6.457$ & $\mathbf{622.9}$ & $\mathbf{9.455}$ & $\mathbf{1.794\times}$ & $\mathbf{-0.010}$ \\
       & \texttt{Llama-3.2}* & \texttt{B1\_unpatched} (no cache patch) & $7.275$ & $0.057$ & $7.443$ & $549.9$ & $7.823$ & $1.009\times$ & $-0.027$ \\
       & \texttt{Llama-3.2}* & \texttt{B1\_compile} (\texttt{+patch\_cache}) & $7.341$ & $0.071$ & $7.381$ & $544.9$ & $7.850$ & $1.000\times$ & $+0.000$ \\
       & \texttt{Llama-3.2}* & \texttt{K1\_rmsnorm} (\texttt{K1+cache}) & $7.683$ & $0.046$ & $7.741$ & $520.6$ & $7.764$ & $0.956\times$ & $-0.086$ \\
       & \texttt{Llama-3.2}* & \texttt{K3\_decode\_attn} (\texttt{K3+cache}) & $5.000$ & $0.047$ & $5.052$ & $799.9$ & $7.846$ & $1.468\times$ & $-0.004$ \\
       & \texttt{Llama-3.2}* & \texttt{NEG\_tiled} (pruned) & $7.107$ & $0.025$ & $7.138$ & $562.8$ & $7.819$ & $1.033\times^\dagger$ & $-0.031$ \\
       & \texttt{Llama-3.2}* & \textbf{\texttt{AK\_gated} (\texttt{K1+K3+cache})} & $\mathbf{4.590}$ & $0.025$ & $4.622$ & $\mathbf{871.4}$ & $\mathbf{7.787}$ & $\mathbf{1.599\times}$ & $\mathbf{-0.063}$ \\
    \midrule
      \multirow{21}{*}{\texttt{train\_lora}} & \texttt{Gemma-4} & \texttt{B1\_compile} & $103.688$ & $2.881$ & $106.502$ & $19{,}752$ & $26.058$ & $1.000\times$ & $+0.000$ \\
       & \texttt{Gemma-4} & \texttt{K1\_rmsnorm} (paired VJP) & $107.878$ & $0.714$ & $109.816$ & $18{,}985$ & $26.066$ & $0.961\times$ & $+0.008$ \\
       & \texttt{Gemma-4} & \texttt{K1\_fwd} (fwd-only Pallas) & $99.263$ & $0.533$ & $100.069$ & $20{,}632$ & $26.141$ & $1.045\times$ & $+0.084$ \\
       & \texttt{Gemma-4} & \texttt{K2\_scan\_ce} ($c=512$) & $100.083$ & $0.310$ & $101.671$ & $20{,}463$ & $23.071$ & $1.036\times$ & $-2.987$ \\
       & \texttt{Gemma-4} & \texttt{NEG\_tiled} (2D MLP VJP) & $110.585$ & $1.068$ & $111.770$ & $18{,}520$ & $26.054$ & $0.938\times$ & $-0.004$ \\
       & \texttt{Gemma-4} & \texttt{AK\_full} (\texttt{K1+K2+K4}) & $100.835$ & $0.652$ & $101.760$ & $20{,}310$ & $23.079$ & $1.028\times$ & $-2.978$ \\
       & \texttt{Gemma-4} & \textbf{\texttt{AK\_gated} (\texttt{K2+K4}, \texttt{K1} off)} & $\mathbf{103.506}$ & $0.193$ & $104.112$ & $\mathbf{19{,}786}$ & $\mathbf{23.071}$ & $\mathbf{1.002\times}$ & $\mathbf{-2.987}$ \\
       & \texttt{Qwen3-4B} & \texttt{B1\_compile} & $135.089$ & $0.561$ & $135.756$ & $15{,}160$ & $28.018$ & $1.000\times$ & $+0.000$ \\
       & \texttt{Qwen3-4B} & \texttt{K1\_rmsnorm} (paired VJP) & $132.518$ & $0.710$ & $134.499$ & $15{,}455$ & $27.991$ & $1.019\times$ & $-0.027$ \\
       & \texttt{Qwen3-4B} & \texttt{K1\_fwd} (fwd-only Pallas) & $140.309$ & $2.499$ & $143.085$ & $14{,}596$ & $28.002$ & $0.963\times$ & $-0.016$ \\
       & \texttt{Qwen3-4B} & \texttt{K2\_scan\_ce} ($c=512$) & $139.129$ & $1.463$ & $141.044$ & $14{,}720$ & $26.870$ & $0.971\times$ & $-1.148$ \\
       & \texttt{Qwen3-4B} & \texttt{NEG\_tiled} (2D MLP VJP) & $148.513$ & $1.399$ & $150.104$ & $13{,}790$ & $28.019$ & $0.910\times$ & $+0.001$ \\
       & \texttt{Qwen3-4B} & \textbf{\texttt{AK\_full} (\texttt{K1+K2})} & $\mathbf{138.795}$ & $0.638$ & $141.167$ & $\mathbf{14{,}756}$ & $\mathbf{26.843}$ & $\mathbf{0.973\times}$ & $\mathbf{-1.175}$ \\
       & \texttt{Qwen3-4B} & \texttt{AK\_gated} (\texttt{K2}, \texttt{K1} off) & $137.429$ & $1.117$ & $139.881$ & $14{,}902$ & $26.870$ & $0.983\times$ & $-1.148$ \\
       & \texttt{Llama-3.2}* & \texttt{B1\_compile} & $92.893$ & $1.720$ & $95.198$ & $22{,}047$ & $20.736$ & $1.000\times$ & $+0.000$ \\
       & \texttt{Llama-3.2}* & \texttt{K1\_rmsnorm} (paired VJP) & $93.120$ & $0.632$ & $93.757$ & $21{,}993$ & $20.753$ & $0.998\times$ & $+0.017$ \\
       & \texttt{Llama-3.2}* & \texttt{K1\_fwd} (fwd-only Pallas) & $91.715$ & $0.249$ & $92.268$ & $22{,}330$ & $20.740$ & $1.013\times$ & $+0.003$ \\
       & \texttt{Llama-3.2}* & \texttt{K2\_scan\_ce} ($c=512$) & $96.663$ & $0.173$ & $98.007$ & $21{,}187$ & $19.771$ & $0.961\times$ & $-0.965$ \\
       & \texttt{Llama-3.2}* & \texttt{NEG\_tiled} (2D MLP VJP) & $93.920$ & $0.999$ & $95.709$ & $21{,}806$ & $20.743$ & $0.989\times$ & $+0.006$ \\
       & \texttt{Llama-3.2}* & \texttt{AK\_full} (\texttt{K1+K2}) & $102.678$ & $0.647$ & $103.430$ & $19{,}946$ & $19.788$ & $0.905\times$ & $-0.949$ \\
       & \texttt{Llama-3.2}* & \textbf{\texttt{AK\_gated} (\texttt{K2}, \texttt{K1} off)} & $\mathbf{94.917}$ & $2.198$ & $97.604$ & $\mathbf{21{,}577}$ & $\mathbf{19.771}$ & $\mathbf{0.979\times}$ & $\mathbf{-0.965}$ \\
    \bottomrule
  \end{tabular}
  \end{adjustbox}
\end{table*}

Table~\ref{tab:suite2} reports all 42 isolated-subprocess whole-model ablations ($B=4, S=512$ for prefill and LoRA training; $B=4, S=1, \text{KV}=512$ for \texttt{StaticCache} decode; supplementary $B=8$ decode and full-parameter runs reach $2.665\times$ on \texttt{Qwen3} $B=8$ \texttt{decode\_kv} and $-5.987$\,GiB on \texttt{Gemma-4} $B=8$ full training). Four findings emerge.

\paragraph{1. Epilogue Severance Without VMEM OOM Confounding (NEG-Tiled).}
In our untiled Pallas MLP pilot, $4/4$ compilation cells failed with \texttt{e1001: Compile\allowbreak Time\allowbreak Scoped\allowbreak Vmem\allowbreak Oom} ($36$--$57$\,MiB requested vs.\ $32$--$44$\,MiB budget). By contrast, \texttt{NEG\_tiled} compiles cleanly across all 9 model--regime cells yet reduces LoRA training throughput on every model: $0.938\times$ ($-6.2\%$) on \texttt{Gemma-4} ($103.69 \rightarrow 110.59$\,ms), $0.910\times$ ($-9.0\%$) on \texttt{Qwen3-4B} ($135.09 \rightarrow 148.51$\,ms), and $0.989\times$ ($-1.1\%$) on \texttt{Llama-3.2-3B} ($92.89 \rightarrow 93.92$\,ms), as well as $0.932\times$ ($-6.8\%$) on \texttt{Qwen3-4B} prefill, confirming that severing XLA's \texttt{kOutput} epilogue hurts performance even when VMEM fits.

\paragraph{2. Paired VJPs (K1) vs.\ Forward-Only Calls (K1-Fwd) and PLE Scope (K4).}
On \texttt{Qwen3-4B} LoRA training ($\phi = 6.78\times$ backward op fragmentation), paired \texttt{K1} reaches $132.52$\,ms ($1.019\times$), beating forward-only \texttt{K1\_fwd} ($140.31$\,ms, $0.963\times$) by $5.9\%$ because AOTAutograd's decomposed backward re-materializes intermediate variance tensors across $145$ boundaries. On \texttt{Gemma-4-E2B} ($242$ heterogeneous boundaries including $[71{,}680, 256]$ PLE norms), adding backward custom calls doubles retiling overhead ($107.88$\,ms vs.\ $99.26$\,ms for \texttt{K1\_fwd}), which Rule~1b avoids by disabling \texttt{K1} in \texttt{AK\_gated} ($103.51$\,ms, $-2.987$\,GiB HBM). Note that in LoRA training, base PLE tables are already frozen, so \texttt{K2} alone and \texttt{K2+K4} achieve identical $-2.987$\,GiB savings; when PLE gradients are active ($B=2, S=512$), \texttt{K4} independently saves $-4.376$\,GiB in full-parameter training and \texttt{K2+K4} saves $-5.871$\,GiB ($-21.5\%$) in head-frozen training.

\paragraph{3. Zero-Shot Outer Selection on Held-Out Llama-3.2-3B-Instruct.}
Applying \texttt{plan\_\allowbreak outer\_\allowbreak search} to held-out \texttt{Llama-3.2-3B} baseline traces with zero threshold changes transfers cleanly across all three regimes. On prefill, it prunes \texttt{mlp\_gated} ($53.89\%$ active, \texttt{kOutput=True}) and conservatively prunes \texttt{rmsnorm} ($0.04\%$, $\tau^{\text{tile}}=2.0\times$), keeping \texttt{B1\_compile} (single-run \texttt{K1} shows a slight $1.029\times$ uptick at $+0.048$\,GiB HBM, unverified at $N=6$). On \texttt{decode\_kv}, it prunes \texttt{mlp\_gated} ($30.63\%$) and standalone \texttt{rmsnorm} ($c_f = 57 < 100$, consistent with standalone \texttt{K1}'s $0.956\times$ slowdown) while selecting \texttt{decode\_sdpa} ($46.44\%$ active, $128\times$ padding, priority $65.1$), delivering $1.468\times$ via \texttt{K3} alone ($7.341 \rightarrow 5.000$\,ms) and $1.599\times$ ($4.590$\,ms) when \texttt{AK\_gated} co-activates \texttt{K1+K3}, then converging idempotently to an empty selection set post-optimization (\texttt{decode\_sdpa} $= 0.02\%$). On LoRA training, it prunes \texttt{mlp\_gated} ($5.65\%$) and \texttt{rmsnorm} ($\bar{s}=0.011\% < 0.045\%$) while selecting \texttt{lm\_head\_ce}, matching Table~\ref{tab:suite2} where \texttt{AK\_gated} ($94.92$\,ms, $-0.965$\,GiB HBM) beats \texttt{AK\_full} ($102.68$\,ms) by $+8.2\%$. Because \texttt{Llama-3.2-3B} uses dense causal KV layers without \texttt{Static\allowbreak Sliding\allowbreak Window\allowbreak Layer}'s Python-int counter, \texttt{B1\_unpatched} ($7.275$\,ms) and \texttt{B1\_compile} ($7.341$\,ms) match within $0.9\%$.

\begin{figure*}[t]
  \centering
  \includegraphics[width=\textwidth]{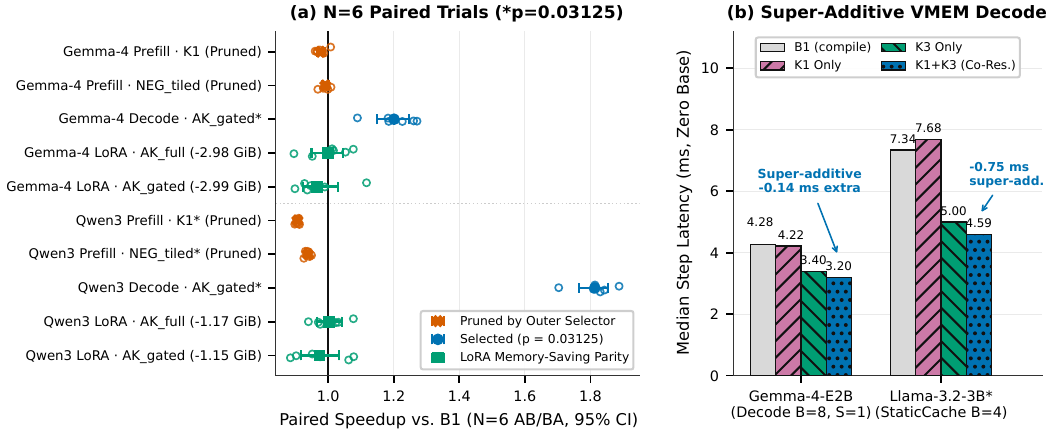}
  \caption{Counterbalanced $N=6$ statistical validation and super-additive VMEM residency on Cloud TPU v7x. \textbf{(a)} Paired speedup ratios across $96$ counterbalanced \texttt{AB/BA} isolated subprocesses ($N=6$ pairs per row, 10,000-sample bootstrap $95\%$ CIs, exact two-sided Wilcoxon $p$-values): every statistically significant win ($p=0.03125$) is selected by the outer HLO selector and every statistically significant regression ($p=0.03125$) is pruned, while LoRA training achieves statistical latency parity ($p \in [0.4375, 1.0000]$) at $-1.18$ to $-2.99$\,GiB lower HBM. \textbf{(b)} Super-additive latency reduction when combining \texttt{K1} (Pallas RMSNorm) and \texttt{K3} (unpadded GQA decode) on \texttt{Gemma-4-E2B} ($B=8$ decode) and held-out \texttt{Llama-3.2-3B-Instruct} ($B=4$ \texttt{StaticCache} decode).}
  \Description{Panel (a) shows N=6 paired speedup distributions and 95\% CIs for Gemma-4-E2B and Qwen3-4B; Panel (b) shows super-additive latency reductions when combining K1 Pallas RMSNorm and K3 unpadded GQA decode on Gemma-4-E2B and Llama-3.2-3B.}
  \label{fig:n6_superadditive}
\end{figure*}

\paragraph{4. Super-Additive VMEM Residency Under Unpadded Decode.}
Figure~\ref{fig:n6_superadditive}(b) exposes a non-separable cross-operator interaction on held-out \texttt{Llama-3.2-3B} \texttt{decode\_kv}. Enabling \texttt{K1} alone slows decode by $-0.342$\,ms ($7.341 \rightarrow 7.683$\,ms, $0.956\times$) while 28 Mosaic FlashAttention custom calls still contend for VMEM, whereas \texttt{K3} alone saves $2.341$\,ms ($7.341 \rightarrow 5.000$\,ms, $1.468\times$). Co-activating \texttt{K1+K3} in \texttt{AK\_gated} cuts latency an additional $-0.410$\,ms to $4.590$\,ms ($1.599\times$), producing a $+0.752$\,ms super-additive interaction delta. The same synergy holds on \texttt{Gemma-4} stateless $B=8, S=1$ decode (no KV cache; distinct from Figure~\ref{fig:staircase_k01}(a)'s $\text{KV}=512$ \texttt{StaticCache} decode): $4.277 \rightarrow 4.216$\,ms with \texttt{K1}, $3.399$\,ms with \texttt{K3}, and $3.202$\,ms with \texttt{K1+K3}, a $+0.136$\,ms super-additive gain further reduced to $3.059$\,ms ($1.398\times$) with 1D-weight staging.

\subsection{Counterbalanced \texorpdfstring{$N=6$}{N=6} Statistical Validation}
\label{sec:eval_stats}

\begin{table*}[t]
  \caption{Counterbalanced \texttt{AB/BA} isolated-subprocess trials ($N=6$ pairs per row, $96$ subprocesses total across \texttt{Gemma-4-E2B} and \texttt{Qwen3-4B}). Both paired median (\textbf{Pair Med.}) and geometric mean (\textbf{Geomean [95\% CI]}) speedups vs.\ \texttt{B1\_compile} are reported; $p = 0.03125 = (1/2)^5$ is the exact minimum two-sided Wilcoxon signed-rank $p$-value at $N=6$ ($^\ddagger$one-sided Wilcoxon $p = 0.03125$).}
  \label{tab:suite3}
  \centering
  \scriptsize
  \setlength{\tabcolsep}{3.1pt}
  \begin{adjustbox}{max width=\textwidth}
  \begin{tabular}{@{}lllrrrrrrr@{}}
    \toprule
    \textbf{Model} & \textbf{Regime} & \textbf{Candidate} & \textbf{\texttt{B1} Med.} & \textbf{Cand.\ Med.} & \textbf{Pair} & \textbf{Geomean} & \textbf{Wilcoxon} & \textbf{Paired} & \textbf{Mean $\Delta$HBM} \\
    & & \textbf{(Selector Action)} & \textbf{[IQR] (ms)} & \textbf{[IQR] (ms)} & \textbf{Med.} & \textbf{[95\% CI]} & \textbf{2-Sided $p$} & \textbf{$t$-Test $p$} & \textbf{(GiB)} \\
    \midrule
    \multirow{5}{*}{\texttt{Gemma-4}}
      & \texttt{prefill} & \texttt{K1\_rmsnorm} (pruned) & $19.10$ [$0.18$] & $19.38$ [$0.29$] & $0.971\times$ & $0.977\times$ [$0.966, 0.991$] & $0.0625^\ddagger$ & $2.33\text{e-}2$ & $-0.001$ \\
      & \texttt{prefill} & \texttt{NEG\_tiled} (pruned) & $19.10$ [$0.18$] & $19.20$ [$0.11$] & $0.993\times$ & $0.991\times$ [$0.981, 1.001$] & $0.15625$ & $1.75\text{e-}1$ & $-0.004$ \\
      & \textbf{\texttt{decode\_kv}} & \textbf{\texttt{AK\_gated} (selected)} & $4.79$ [$0.10$] & $\mathbf{3.95}$ [$\mathbf{0.14}$] & $\mathbf{1.206\times}$ & $\mathbf{1.201\times}$ [$\mathbf{1.149, 1.247}$] & $\mathbf{0.03125}$ & $\mathbf{4.82\textbf{e-}4}$ & $+0.005$ \\
      & \texttt{train\_lora} & \texttt{AK\_full} (\texttt{K1+K2+K4}) & $100.32$ [$4.37$] & $101.22$ [$4.72$] & $1.014\times$ & $0.999\times$ [$0.949, 1.046$] & $0.84375$ & $9.70\text{e-}1$ & $\mathbf{-2.978}$ \\
      & \textbf{\texttt{train\_lora}} & \textbf{\texttt{AK\_gated} (selected)} & $100.32$ [$4.37$] & $104.38$ [$5.20$] & $0.941\times$ & $0.967\times$ [$0.922, 1.029$] & $0.4375$ & $3.37\text{e-}1$ & $\mathbf{-2.987}$ \\
    \midrule
    \multirow{5}{*}{\texttt{Qwen3-4B}}
      & \texttt{prefill} & \textbf{\texttt{K1\_rmsnorm} (pruned)} & $32.26$ [$0.24$] & $35.59$ [$0.10$] & $\mathbf{0.907\times}$ & $\mathbf{0.906\times}$ [$\mathbf{0.902, 0.910}$] & $\mathbf{0.03125}$ & $\mathbf{2.16\textbf{e-}7}$ & $+0.000$ \\
      & \texttt{prefill} & \textbf{\texttt{NEG\_tiled} (pruned)} & $32.26$ [$0.24$] & $34.39$ [$0.08$] & $\mathbf{0.938\times}$ & $\mathbf{0.938\times}$ [$\mathbf{0.931, 0.944}$] & $\mathbf{0.03125}$ & $\mathbf{1.29\textbf{e-}5}$ & $-0.001$ \\
      & \textbf{\texttt{decode\_kv}} & \textbf{\texttt{AK\_gated} (selected)} & $11.02$ [$0.21$] & $\mathbf{6.08}$ [$\mathbf{0.15}$] & $\mathbf{1.822\times}$ & $\mathbf{1.813\times}$ [$\mathbf{1.764, 1.854}$] & $\mathbf{0.03125}$ & $\mathbf{8.36\textbf{e-}8}$ & $-0.005$ \\
      & \textbf{\texttt{train\_lora}} & \textbf{\texttt{AK\_full} (selected)} & $138.60$ [$11.14$] & $138.65$ [$3.71$] & $1.000\times$ & $1.002\times$ [$0.967, 1.041$] & $1.0000$ & $9.04\text{e-}1$ & $\mathbf{-1.175}$ \\
      & \texttt{train\_lora} & \texttt{AK\_gated} (\texttt{K2} only) & $138.60$ [$11.14$] & $142.18$ [$13.29$] & $0.964\times$ & $0.973\times$ [$0.917, 1.033$] & $0.5625$ & $4.46\text{e-}1$ & $\mathbf{-1.148}$ \\
    \bottomrule
  \end{tabular}
  \end{adjustbox}
\end{table*}

Under counterbalanced \texttt{AB/BA} isolated-subprocess trials ($N=6$ pairs per row, $96$ subprocesses total; Table~\ref{tab:suite3} and Figure~\ref{fig:n6_superadditive}(a)), every statistically unanimous speedup is selected by Algorithm~\ref{alg:selector} and every unanimous regression is pruned. On \texttt{decode\_kv}, \texttt{AK\_gated} achieves $1.206\times$ paired median speedup on \texttt{Gemma-4-E2B} ($1.201\times$ geomean, $95\%$ CI $[1.149, 1.247]$, $p = 0.03125$) and $1.822\times$ on \texttt{Qwen3-4B} ($1.813\times$ geomean, $95\%$ CI $[1.764, 1.854]$, $t$-test $p = 8.36 \times 10^{-8}$). Conversely, Rules~1 and~1b prune both unanimous prefill regressions on \texttt{Qwen3-4B}, namely \texttt{K1\_rmsnorm} ($0.907\times$, $p = 2.16 \times 10^{-7}$) and \texttt{NEG\_tiled} ($0.938\times$, $p = 1.29 \times 10^{-5}$), as well as \texttt{Gemma-4} prefill \texttt{K1\_rmsnorm} ($0.971\times$, $^\ddagger$one-sided Wilcoxon $p = 0.03125$, paired $t$-test $p = 2.33 \times 10^{-2}$). In LoRA training, \texttt{autokernel} maintains statistical step-time parity ($p \in [0.4375, 1.0000]$, $95\%$ CIs spanning $1.0\times$) while lowering peak HBM on $6/6$ trials by $-2.987$\,GiB ($-11.5\%$) on \texttt{Gemma-4-E2B} and $-1.175$\,GiB ($-4.2\%$) on \texttt{Qwen3-4B}.

\subsection{Hardware Causal Attribution via XProf Traces}
\label{sec:eval_xprof}

Seven 3-step XProf 2.24.2 hardware traces provide direct causal attribution for both speedups and negative controls, including the apparent $^\dagger +2.1\%$ wall-clock uptick of \texttt{NEG\_tiled} on \texttt{Llama-3.2} prefill in Table~\ref{tab:suite2}:
\begin{enumerate}
  \item \textbf{Epilogue severance in \texttt{NEG\_tiled}:} On \texttt{Gemma-4} and \texttt{Llama-3.2} prefill ($B=4, S=512$), replacing native \texttt{kOutput} MLP fusions with 2D-tiled Pallas calls adds $6.018$\,ms (35 GeGLU calls) and $3.556$\,ms (28 SwiGLU calls) of opaque custom-call time. The resulting \texttt{T(16,128)} boundary copies inflate downstream \texttt{loop fusion} HBM traffic by $+25.0\%$ ($13.54 \rightarrow 16.92$\,GB on \texttt{Gemma-4}) and $+76.2\%$ ($7.14 \rightarrow 12.58$\,GB on \texttt{Llama-3.2}), raise hardware \texttt{HBM Rd+Wr} occupancy on \texttt{Llama-3.2} from $17.89\%$ to $20.65\%$ ($+1.34$\,GiB/step of unattributed gate/up traffic), and prevent residual buffer reuse on \texttt{Gemma-4} ($+1.98$\,GiB runtime heap: $10.85 \rightarrow 12.83$\,GiB).
  \item \textbf{Held-out \texttt{Llama-3.2-3B} \texttt{decode\_kv}:} Across the 3-step XProf trace, switching from \texttt{B1} to \texttt{AK\_gated} removes all 28 per-step \texttt{scaled\_\allowbreak dot\_\allowbreak product\_\allowbreak cudnn\_\allowbreak attention} custom calls ($6.302 \rightarrow 0.000$\,ms), all 85 per-step \texttt{pad} ops ($1.346$\,ms / $5.62$\,GB $\rightarrow 0$), and all 57 per-step mask \texttt{broadcast} ops ($0.370$\,ms / $2.91$\,GB $\rightarrow 0$). In their place, 56 per-step native XLA GQA contractions run alongside cleaner \texttt{convolution fusion} co-scheduling ($8.140 \rightarrow 7.995$\,ms) and 57 per-step ($171$ across 3 steps) 1D-weight Pallas RMSNorm calls totaling $19.01\,\mu$s ($\approx 0.111\,\mu$s/call), cutting active TensorCore \texttt{XLA Ops} time $1.883\times$ ($17.312 \rightarrow 9.194$\,ms) and raising HBM roofline efficiency from $32.22\%$ ($1{,}106.2$\,GiB/s) to $45.57\%$ ($1{,}564.3$\,GiB/s).
  \item \textbf{Held-out \texttt{Llama-3.2-3B} LoRA training and remaining bottlenecks:} Both \texttt{B1} and \texttt{AK\_gated} execute compiled foreach \texttt{AdamW.\allowbreak step} inside a single $1.11$\,ms/step HLO module, while \texttt{K2}'s HLO \texttt{while} scan loop removes the $501.0$\,MiB forward logit and $1{,}002.0$\,MiB \texttt{fp32} backward softmax buffers ($-0.97$\,GiB heap) at $+1.47\%$ 3-step span ($286.52 \rightarrow 290.72$\,ms) from chunk recomputation ($+4.81$\,TFLOP, lifting MXU busy $28.39\% \rightarrow 29.89\%$). Post-optimization traces rank the three remaining bottlenecks: weight-HBM-bound dense decode projections ($60.4\%$ of decode span), unfused PyTorch autograd \texttt{tt\_\allowbreak jit\_\allowbreak add} LoRA gradient accumulations ($392$ single-op launches/step accounting for $25.8\%$ of training host span), and inter-step decode host dispatch gaps ($30.5\%$ span) alongside SparseCore \texttt{copy-done} transfers inside the scan backward pass ($9.8\%$ span).
\end{enumerate}

\section{Related Work}
\label{sec:related}

\paragraph{Automated Kernel Synthesis and Schedule Search.}
Automated tensor compilers and kernel generators, including TVM~\cite{Chen2018automated}, Ansor~\cite{Zheng2020ansor}, Triton~\cite{Tillet2019triton}, ThunderKittens~\cite{Spector2025thunderkittens}, and Mirage~\cite{Wu2025mirage}, automate tile sizing, software pipelining, and graph superoptimization primarily for GPUs. Recent LLM-driven evolutionary and search-based systems such as AlphaEvolve~\cite{Novikov2025alphaevolve}, KernelEvolve~\cite{Liao2026kernelevolve}, and K-Search~\cite{Cao2026search}, along with benchmarks like KernelBench~\cite{Ouyang2025kernelbench}, evaluate candidate kernels on isolated operator harnesses. That evaluation contract breaks on whole-graph XLA TPU targets: without outer HLO epilogue and tile-layout gating, standalone speedups reverse sign inside compiled prefill and training graphs. \texttt{autokernel} complements inner kernel synthesis by placing an XProf-driven boundary selector above microarchitectural search.

\paragraph{Whole-Graph ML Compilers and Custom-Call Boundaries.}
PyTorch~2~\cite{Ansel2024pytorch}, JAX~\cite{Bradbury2018jax}, and native \texttt{torch\_tpu}~\cite{TorchTpuCustomKernels2026} rely on whole-graph tracing and XLA's global fusion and tiled-layout passes~\cite{OpenXlaTiledLayout2026,CloudTpuSystemArch2026} to hide HBM latency on systolic TPU accelerators~\cite{Jouppi2017datacenter,Jouppi2023optically}. Custom escape hatches such as Pallas Mosaic~\cite{JaxPallasDocs2026} give developers direct control over VMEM and VREG schedules, yet lower to opaque \texttt{tpu\_custom\_call} instructions~\cite{OpenXlaXprofCustomCall2026} that block fusion and hide FLOP/byte accounting from XLA's scheduler. Prior TPU optimization recipes~\cite{TpuRecipesGemma4Ironwood2026} tune compiler flags or hand-pick kernels per model; by contrast, our work characterizes the exact \texttt{kOutput} epilogue-severance and \texttt{T(8,128)}$\leftrightarrow$\texttt{T(16,128)} retiling penalties in XProf telemetry and encodes them as deterministic, architecture-transferable pruning gates.

\paragraph{Attention and Memory-Efficient Training Kernels.}
FlashAttention~\cite{Dao2022flashattention,Dao2024flashattention2} eliminates attention HBM round-trips via on-chip tiling, while PagedAttention~\cite{Kwon2023efficient}, RadixAttention~\cite{Zheng2024sglang}, and GQA~\cite{Ainslie2023training} reduce KV-cache memory and bandwidth during serving. Under compiled Hugging Face \texttt{StaticCache} on TPU v7x, routing $S=1$ decode through Mosaic FlashAttention introduces $128\times$ query-padding waste; \texttt{K3} restores unpadded GQA contractions with \texttt{fp32} logit accumulation inside full-graph compilation. For training memory, Cut Cross-Entropy~\cite{Wijmans2025cut} and Liger-Kernel~\cite{Hsu2024liger} fuse linear cross-entropy in Triton on GPUs, while OpenXLA Tokamax~\cite{OpenXlaTokamax2026} supplies Mosaic TPU kernels in JAX. Because Tokamax's Mosaic cross-entropy requires vocabulary-dividing tiles and omits logit softcapping and \texttt{-100} prompt-mask normalization, \texttt{K2} replaces it with XLA-compiled \texttt{jax.lax.scan} chunking that supports arbitrary prime-factorized vocabularies and \texttt{Gemma-4} softcapping at $1.57\times$ to $8.86\times$ higher throughput.

\section{Limitations, Future Work, and Conclusion}
\label{sec:conclusion}

\paragraph{Limitations.}
Four scope boundaries govern our results. First, all measurements run on a single Cloud TPU v7x core; Rule~1b's amortization thresholds ($\bar{s}_f \ge 0.045\%, \phi_f \ge 4.0$) were calibrated on \texttt{Gemma-4-E2B} and \texttt{Qwen3-4B} and validated zero-shot on one held-out family (\texttt{Llama-3.2-3B}). Second, decode experiments target compiled Hugging Face \texttt{StaticCache} rather than paged continuous-batching runtimes (\texttt{vLLM}~\cite{Kwon2023efficient}, \texttt{SGLang}~\cite{Zheng2024sglang}) with ragged block tables. Third, held-out \texttt{Llama-3.2-3B-Instruct} completed numerical parity, 100-step LoRA convergence, all 14 isolated whole-model ablations, XProf trace audits, and zero-shot selector verification, but did not undergo $N=6$ repeated \texttt{AB/BA} trials after the shared \texttt{tpu7x} nodepool scaled to zero. Fourth, model-level XProf captures omit LLO register telemetry (unlike standalone \texttt{k01}), and XLA assigns zero FLOPs and bytes to opaque \texttt{tpu\_\allowbreak custom\_\allowbreak call} ops, making model-level roofline numbers conservative lower bounds cross-checked against hardware \texttt{HBM Rd+Wr} counters.

\paragraph{Future Work.}
Our post-optimization XProf traces and single-chip scope point directly to four follow-on directions:
\begin{itemize}
  \item \textbf{Weight-quantized decode projections:} Dense decode GEMMs now represent $60.4\%$ of active decode span on \texttt{Llama-3.2-3B}; extending the outer selector to choose between \texttt{bf16} XLA contractions and INT8/INT4 weight-quantized Pallas GEMMs across batch sizes $B \ge 16$ targets the primary remaining inference wall.
  \item \textbf{Fused LoRA gradient accumulation:} Collapsing the $392$ per-step eager \texttt{tt\_\allowbreak jit\_\allowbreak add} LoRA gradient launches ($25.8\%$ of training host span) and SparseCore \texttt{copy-done} transfers inside the scan backward pass ($9.8\%$ span) into compiled HLO loops would recover substantial training headroom.
  \item \textbf{Cross-generation and multi-chip TPU transfer:} Validating the bi-level selector on TPU v5e~\cite{CloudTpuV5eDocs2026} and v6e~\cite{CloudTpuV6eDocs2026} (where MXU dimensions and scoped-VMEM capacity differ) and integrating collective communication boundaries under multi-chip SPMD sharding.
  \item \textbf{Ragged paged-attention serving:} Generalizing \texttt{K3} and the outer boundary gates to continuous-batching engines with dynamic block tables and mixed prefill--decode batches.
\end{itemize}

\paragraph{Conclusion.}
Isolated kernel micro-benchmarks measure the wrong objective for whole-graph XLA compilers. On Cloud TPU v7x, the decisive question is not whether a hand-tuned or synthesized Pallas kernel beats XLA in isolation, but whether its local speedup outweighs the epilogue severance and HBM tile-retiling overhead of crossing an opaque custom-call boundary. By pairing a profiling-driven outer selector with compile-clean graph repairs, algebraic scan rewrites, and hardware-guided VMEM kernels, AutoKernel turns negative custom-call regressions into consistent decode speedups and multi-gigabyte training memory savings across three transformer families without sacrificing numerical fidelity.

\clearpage

\bibliographystyle{plainnat}
\bibliography{references}

\end{document}